\documentclass[11pt]{article}

\usepackage[margin=1in]{geometry}
\usepackage{amsmath,amsthm,amssymb,mathtools}
\IfFileExists{newtxtext.sty}{\usepackage{newtxtext,newtxmath}}{\usepackage{mathptmx}}
\usepackage{bm}
\usepackage{booktabs,array,multirow}
\usepackage{graphicx}
\usepackage{float}
\usepackage[font=small,skip=6pt]{caption}
\usepackage[authoryear,round]{natbib}
\usepackage{xcolor}
\usepackage{tikz}
\usetikzlibrary{arrows.meta,positioning,fit,calc}
\usepackage{xifthen}
\usepackage[colorlinks=true,linkcolor=red!45!black,citecolor=red!45!black,urlcolor=red!45!black]{hyperref}
\usepackage{microtype}
\definecolor{maroon}{RGB}{80,0,0}
\newcommand{\ket}[1]{\left|#1\right\rangle}
\newcommand{\bra}[1]{\left\langle#1\right|}
\newcommand{\diag}{\operatorname{diag}}
\newcommand{\sgn}{\operatorname{sign}}
\newcommand{\ind}{\mathbf{1}}
\newcommand{\E}{\mathbb{E}}
\newcommand{\Var}{\operatorname{Var}}

\theoremstyle{definition}
\newtheorem{proposition}{Proposition}
\newtheorem{lemma}{Lemma}

\theoremstyle{definition}
\newtheorem{definition}{Definition}
\newtheorem{remark}{Remark}

\tikzset{wire/.style={draw=black!75,line width=.65pt},
 gate/.style={draw=maroon,fill=white,rounded corners=1pt,minimum height=7mm,inner xsep=5pt,font=\small,align=center},
 multi/.style={gate,fill=maroon!5},
 labelc/.style={font=\small,align=center}}

\title{\textbf{Signal In, Denoised Signal Out:\\
Quantum Wavelet Hard Thresholding\\
with a Data-Generated Kraus Mask}}
\author{Brani Vidakovic\\[2pt]
\small Department of Statistics, Texas A\&M University}
\date{January 2027}

\begin{document}
\maketitle

\begin{abstract}
We construct a fully coherent approximation to wavelet hard thresholding with
a threshold estimated from the encoded data. The noisy signal enters as a
reusable state-preparation unitary and the denoised signal leaves as a
heralded quantum state. No coefficient, noise estimate, threshold or keep/kill
decision is measured or supplied classically. A Hermitian, involutory
threshold block encodes the difference between each normalized coefficient
energy and a level-dependent multiple of the finest-band energy, with one
loader call and one inverse call. A data-independent sign polynomial, applied
by quantum singular value transformation, turns the block into a Kraus mask.
We prove that, under simple endpoint conditions, hard thresholding is the only
ratio-based rule that factors through this difference, and that no fixed
instrument acting on one copy of the state realizes the exact rule. We bound
the approximation error and give an unbiased signed readout with explicit
variance. The global-threshold circuit uses $2\log_2N+5$ logical qubits. At
fixed design parameters the polynomial degree is $O(N/\log N)$ for the global
cutoff and $O(N)$ for levelwise cutoffs with a fixed smallest band. A
degree-five Aer run at $N=8$ verifies the loader-only circuit. Larger
experiments use classically compiled success dilations and not full phase
sequences. Over 50,000 noise draws at $N=1024$, the levelwise rule with the
finest-band energy estimate has lower mean RMSE than the global rule for
Doppler, Blocks and Bumps, and the two are nearly equal for HeaviSine. When
strong signal enters the finest band, the median absolute deviation is a
better noise estimate, and we outline a coherent version. No speedup is
claimed for classical input data.
\end{abstract}


\section{Introduction}
\label{sec:intro}

Wavelet shrinkage estimates a function from noisy samples by transforming the
data, shrinking or discarding small coefficients, and transforming back
\citep{DJ1994,Donoho1995,Vidakovic1999}.  Its most widely used form,
universal hard thresholding, keeps a coefficient $d_i$ only when
$|d_i|>\widehat\sigma\sqrt{2\log N}$, with $\widehat\sigma$ estimated from
the finest detail band.  Many refinements change only the threshold: smaller
constants, minimax and levelwise thresholds, SURE
\citep{DonohoJohnstone1995} and Bayesian rules \citep{ASS1998,Vidakovic1998}.
Others change the shape of the rule, replacing the keep-or-kill decision by
soft thresholding \citep{Donoho1995}, firm shrinkage \citep{GaoBruce1997}, the
nonnegative garrote \citep{Gao1998} or a posterior mean.  In every case the
procedure is linear apart from one step, a coordinatewise decision whose threshold is
computed from the data.

\paragraph{Quantum wavelet transforms.}  The linear part has a long quantum
history.  \citet{Hoyer1997} and \citet{FijanyWilliams1998} showed that the
Haar and Daubechies-4 transforms of a vector of length $N=2^J$ can be carried
out on $J$ qubits with a number of gates polynomial in $J$.  The one-level
transform factors into a small kernel acting on the least significant qubit
and a perfect-shuffle permutation, which is a cheap permutation of qubits.  The pyramid algorithm repeats this step on ever smaller registers, conditioned on
the remaining qubits.  \citet{Klappenecker1999} extended the construction to
wavelet packets.  Later work covers multilevel and multidimensional transforms
\citep{LiEtAl2018}, gives a uniform construction for arbitrary orthogonal
wavelets based on a linear combination of unitaries
\citep{BagherimehrabAspuruGuzik2024}, and treats the undecimated
(nondecimated) transform \citep{Nakahira2021,Vidakovic2025QNDWT}.  For a
filter of fixed length the cost is polylogarithmic in $N$.  In this paper the
transform enters only through the loader $V_y=WA_y$ of
Section~\ref{sec:problem}, and every result holds for any orthogonal or unitary $W$.  The cost of the wavelet circuit is negligible next to the
loader and the sign polynomial
(Section~\ref{sec:resources}).

\paragraph{The missing nonlinear step.}  Under amplitude encoding the wavelet
coefficients are the amplitudes of one state.  This makes the linear part of
shrinkage natural on a quantum device and the nonlinear part difficult, because no register holds an individual
coefficient and the coordinatewise decision cannot be evaluated by reversible arithmetic.  Three routes have been used or are
available.  The first is to measure, that is, to estimate the coefficients by repeated
sampling, threshold them classically and, if needed, reload the result.  The
number of samples grows linearly with $N$, signs are lost unless an
interference reference is added, and the output is classical, so the quantum
transform serves only as a sampler.  The second imports the shrinkage.  \citet{Vidakovic2025} realizes a \emph{given} attenuation vector as a
completely positive trace-preserving (CPTP) map with diagonal Kraus
operators, with the attenuation factors computed classically.  The third
generates the attenuation inside the circuit as a function of each amplitude,
as the coherent BAMS construction does \citep{FullQBAMS2026}.  To turn an
amplitude into a coefficient in units of the noise, that construction must
import the noise
level, the data norm and the prior hyperparameters.  In each route some data-dependent quantity is handled classically.

\paragraph{Signal in, denoised signal out.}  This paper gives a construction with stricter input and output requirements.  The input is a unitary $A_y$ that
prepares the normalized data state, callable repeatedly together with its
inverse and controlled versions.  The output is a heralded quantum state
proportional to the denoised signal, together with an optional unbiased
signed classical readout.  The only classical side information is a set of constants fixed before the
data are seen, namely the transform, the threshold constants and the
polynomial design.  The norm $\|y\|_2$ is used only to convert a classical
readout back to the units of the data, and the denoising does not use it.  The target rule is hard thresholding with a
threshold estimated from the same data, and the circuit applies a polynomial approximation of it
with a controlled error.

\paragraph{Why hard thresholding.}  The choice of hard thresholding follows from the structure of the
problem.  Once the noise level is estimated from the same state, the
decision for coordinate $i$ involves two data-dependent quantities, the
coefficient energy $|a_i|^2$ and the finest-band energy $p_F$, while one
block-encoded operator delivers one number per coordinate.  Hard thresholding
needs only the \emph{sign} of the difference $|a_i|^2-\kappa_{\ell(i)}p_F$,
and a single loader pair can write that difference into a block encoding
(Proposition~\ref{prop:block}).  Soft thresholding, firm
shrinkage, the nonnegative garrote and Bayesian posterior means depend
instead on the \emph{ratio} of the two quantities, and
Proposition~\ref{prop:unique} shows that a step is the only function of the
ratio that is also a function of the difference.  Smooth rules are difficult because they need a quotient of two encoded
quantities, and not because of their smoothness, since a kink is cheaper to
approximate by a polynomial than a jump.  Forming the quotient calls for a
bivariate functional calculus, a coherent
division after amplitude estimation, or the import of $\sigma$ and $\|y\|_2$,
which is the classical input that we exclude (Section~\ref{sec:smooth}).

The main tools are \emph{block encodings}, which place an operator in a
corner of a larger unitary, and \emph{quantum singular value
transformation} (QSVT), which applies a chosen polynomial to the eigenvalues
of a block-encoded operator \citep{GSLW2019,LowChuang2019,Martyn2021}.  QSVT
has been used to transform amplitudes nonlinearly
\citep{Guo2024,RattewRebentrost2023}, where the function is applied to each
amplitude against a fixed scale.  Here the comparison encoded in the block
contains its own data-dependent cutoff.  This also separates the construction
from two related lines of quantum denoising work.  In the first, image and
signal pipelines store coefficients in basis-encoded registers and apply
digital comparators against a supplied threshold
\citep[e.g.,][]{CaraimanManta2013,Chakraborty2020}.  In the second, matrix
singular value thresholding algorithms filter the singular values of an operator and do not act on the amplitudes of a state vector \citep{Duan2017,Duan2018}.
Appendix~\ref{app:literature} reviews these approaches and compares their input and output models.

\paragraph{Quantum notions used in this paper.}  This paragraph explains the quantum terms used below for readers trained in
statistics.  A register of $J$ qubits holds a
unit vector of length $N=2^J$, called a \emph{state}, and amplitude encoding
stores the normalized data vector $y/\|y\|_2$ as such a state.  Measuring the
register returns index $r$ with probability equal to the squared amplitude,
so one measurement is a single draw from a multinomial distribution whose
cell probabilities are the squared normalized data.  Individual values and
their signs are not observed directly.  Circuits act on the whole vector at
once through unitary (rotation) matrices, which is why linear operations such
as the wavelet transform are cheap while coordinatewise nonlinear rules are
not.  Auxiliary qubits, called \emph{ancillas}, play the role of auxiliary
variables.  Measuring them and keeping only runs with a prescribed outcome is
called \emph{postselection} (or \emph{heralding} when the outcome flags a valid output state).  It is the quantum counterpart of the acceptance step in
rejection sampling, and the success probability is the acceptance rate.  The
general description of an operation that also records an outcome is a
\emph{quantum instrument}.  Each outcome is described by a \emph{Kraus
operator}, which in this paper is a diagonal matrix of attenuation factors,
much like a shrinkage vector.  A \emph{block encoding} places a contraction
$B/L$ (where $L\ge\|B\|$ is a scaling factor called the
\emph{subnormalization}) in the upper-left corner of a larger unitary, and
QSVT applies a fixed polynomial to the eigenvalues of $B/L$, in the same way
that a spectral filter acts on the eigenvalues of a covariance matrix.
A \emph{linear combination of unitaries} (LCU) forms a weighted sum
$\sum_k w_k U_k$ by entangling the target register with an ancilla prepared
in amplitudes proportional to $\sqrt{w_k}$ and postselecting on the zero
ancilla state, which scales the resulting operator by $1/\sum_k |w_k|$.
Whenever intermediate ancilla registers are used for reversible comparisons
or arithmetic, they must be reset (``uncomputed'') to $\ket{0}$ before
postselection; otherwise their contents (``residual garbage'') remain
entangled with the index register, so the output is no longer the intended
pure state but a mixture over the garbage values, and amplitudes that should
interfere no longer do.

\paragraph{Outline of the algorithm.}  The procedure acts on a
single observed vector $y$.  In wavelet coordinates, a detail coefficient is
kept when its squared magnitude exceeds a cutoff proportional to the energy
in the finest band, with a proportionality constant that may depend on the
resolution level.  The circuit first encodes, for each coordinate $i$, the
\emph{difference} between these two quantities.  This signed difference is denoted by $\beta_i$
below.  It then applies a fixed polynomial that turns the
difference into a weight near $1$ (keep) or near $0$ (discard).  The inverse
wavelet transform returns a denoised state, and a small reference branch lets
repeated measurements recover \emph{signed} signal values.  The data enter only through the loading unitary $A_y$.
Sections~\ref{sec:construction}--\ref{sec:readout} develop these steps in order, and Section~\ref{sec:experiments} reports the
experiments.

\paragraph{Contributions.}  The paper makes five contributions.  First,
it formulates a family of thresholds $\lambda_\ell=\widehat\sigma t_\ell$ with
data-independent constants $t_\ell$, global or levelwise, whose keep/kill
rule depends only on the normalized state (Lemma~\ref{lem:scale}).  Second,
it proves two structural results, that no fixed instrument on one copy of the
state realizes the rule (Proposition~\ref{prop:nogo}) and that hard
thresholding is
the only ratio-type rule that, under simple endpoint conditions, factors through a single comparison
(Proposition~\ref{prop:unique}).  Third, it constructs a direct threshold
block, a Hermitian involution $U_B=(I\otimes V_y^\dagger\otimes I)D_g(I\otimes V_y\otimes I)$
with one loading call and one inverse, that block-encodes
$\diag(|a_i|^2-\kappa_{\ell(i)}p_F-\eta)/L$ for any orthogonal or unitary
$W$ (Proposition~\ref{prop:block}).  Fourth, it gives a data-generated
Kraus mask built with a sign polynomial fixed by a design rule before any
data are seen (Definition~\ref{def:design},
Propositions~\ref{prop:kraus}--\ref{prop:error}), an unbiased signed readout
with closed-form variance (Proposition~\ref{prop:readout}), and an explicit
resource count separating loader calls per execution, repetitions per
heralded success and readout shots (Section~\ref{sec:resources}).  Fifth, it reports a small loader-only circuit check and paired Donoho--Johnstone
experiments comparing global and levelwise cutoffs with the coherent energy
estimate of the noise level, the robust MAD estimate and signed Aer readout,
together with a repeated-noise study of the two hard rules
(Section~\ref{sec:experiments}).

\paragraph{Scope.}  No computational speedup is claimed for classical input
data.  Loading $N$ arbitrary values costs $\Theta(N)$ gates in general
\citep{Mottonen2005,Shende2006}, and recovering all $N$ outputs requires
sampling \citep{Aaronson2015}.  The contribution is methodological.  We realize a data-adaptive statistical
rule coherently, up to a controlled approximation error, from input to output, within the amplitude-encoding model,
and we state its costs.  The construction is most useful when the denoised state is consumed by a downstream quantum
routine, so that no classical readout is needed, or when the data state is
produced by an upstream quantum process.  In the larger benchmarks of Section~\ref{sec:experiments}, Aer executes classically compiled success dilations, because we do not run QSVT phase sequences at degrees
$d\sim 10^5\text{--}10^6$.  Heralded success rates and shot variances from
those benchmarks do not include phase-synthesis error or full control depth.

\paragraph{Organization.}  Section~\ref{sec:problem} writes the family of
thresholding estimators in amplitude coordinates.  Section~\ref{sec:nogo}
proves the two structural results and explains why smooth shrinkage does not admit the same treatment.  Section~\ref{sec:construction} builds the threshold block
and the Kraus mask, Section~\ref{sec:readout} the signed readout, and
Section~\ref{sec:resources} counts resources and the price of self-scaling.
Section~\ref{sec:experiments} reports the experiments, and
Section~\ref{sec:discussion} discusses limitations and open questions.
Appendix~\ref{app:literature} relates the work to the quantum denoising and QSVT literature, Appendix~\ref{app:poly} details the Chebyshev sign
polynomial, Appendix~\ref{app:coherent-mad} specifies a coherent MAD
extension, and Appendix~\ref{app:repro} records reproducibility details.

\section{Statistical problem and amplitude coordinates}
\label{sec:problem}

This section fixes the family of estimators and rewrites its keep/kill rule in
amplitude coordinates, which are the coordinates the circuit uses.  No quantum
mechanics is needed beyond a change of units.  Every threshold in the family becomes a level constant times a single
data-driven number, $p_F$, shared by all coordinates.

\subsection{Model, estimators, and threshold constants}
\label{sec:constants}

Observe $y_r=f_r+\varepsilon_r$, $r=0,\ldots,N-1$, with $N=2^J$ and
$\varepsilon_r\stackrel{\rm iid}{\sim}N(0,\sigma^2)$.  Let $W$ be a real
orthogonal $N\times N$ wavelet transform.
This includes periodic Haar, Daubechies and Symmlet filters, with the boundary
convention and coefficient layout fixed as part of $W$ \citep{Daubechies1992}.
Write $d=Wy$.  The detail levels are numbered from coarse to fine,
$\ell=\ell_0,\ell_0+1,\ldots,J-1$, and level $\ell$ has $N_\ell=2^\ell$
coefficients.  So the finest level is $\ell=J-1$, with $N/2$ coefficients, and
$2^{\ell_0}$ scaling coefficients remain.  Let $C$ index the scaling coefficients, which are
protected, that is, always retained.  Let $F$ be the finest detail band, that is, level $J-1$, with
$M=|F|=N_{J-1}=N/2$.  For a detail index $i$ write
$\ell(i)\in\{\ell_0,\ldots,J-1\}$ for its level.
In the coarse-to-fine layout level $\ell$ occupies the indices
$2^\ell,\ldots,2^{\ell+1}-1$, so that $C=\{0,\ldots,2^{\ell_0}-1\}$ and
$F=\{N/2,\ldots,N-1\}$.  The letter $\ell$ is used for levels throughout, and $i$ and $j$ are
coefficient indices.  Since $W$ is orthogonal, the noise in the coefficients $d_i$ is again independent
with variance $\sigma^2$.  This statistical model uses a real orthogonal $W$.  The
circuit of Section~\ref{sec:construction} needs only that $W$ is unitary, and it
works for any band $F$ that can be recognized from the index.
Throughout, $\log$ denotes the natural logarithm.

The estimators studied here are hard thresholding rules with the finest-band
energy estimate of $\sigma^2$ and level thresholds proportional to it:
\begin{equation}\label{eq:estimator}
\widehat\sigma^2=\frac1M\sum_{i\in F}|d_i|^2,\qquad
\lambda_\ell=\widehat\sigma\,t_\ell,\qquad
\widehat f=W^\dagger\diag(m)\,d,\qquad
m_i=\begin{cases}1,& i\in C,\\ \ind\{|d_i|>\lambda_{\ell(i)}\},& i\notin C.\end{cases}
\end{equation}
The constants $t_\ell\ge0$ are fixed before the data are seen.  The scale
estimate $\widehat\sigma^2$ is the Gaussian maximum-likelihood estimate (MLE)
of $\sigma^2$ when the finest-band coefficients are modeled as independent
zero-mean noise, and it is one scale shared by all levels.  The coherent
construction uses it because it is a single quadratic functional of the
state: $\widehat\sigma^2=\|y\|_2^2\,p_F/M$, with $p_F$ the finest-band energy
of Section~\ref{sec:amp}, enters the threshold block as a shift.  When the
finest band carries signal, $\widehat\sigma^2$ is biased upward.  Donoho and
Johnstone recommend the more robust estimate
$\widehat\sigma_{\rm MAD}={\rm median}_{i\in F}|d_i|/0.6745$ \citep{DJ1994}.
It is not a quadratic functional, and a coherent version needs an additional
circuit (Appendix~\ref{app:coherent-mad}).  Section~\ref{sec:experiments}
runs the circuit rule with $\widehat\sigma$ of \eqref{eq:estimator} and
reports the MAD alongside it where the two differ.

We consider two choices of data-independent constants that enter the circuit
as fixed rotation angles, written in unit-variance normalized form, i.e., we
generate noise with $\sigma=1$ and rescale the clean signal to the target
${\rm RSNR} = \|f\|_2/(\sqrt N\,\sigma)$.  For general noise levels, thresholds
scale proportionally by $\widehat{\sigma}$.  The \emph{global} rule sets
$t_\ell = \sqrt{c\log N}$ for every level; with $c = 2$ this corresponds to
the universal threshold $\sqrt{2\log N}$ of \citet{DJ1994}, calibrated so
that pure noise is removed with high probability.  The \emph{levelwise} rule
sets $t_\ell = \sqrt{c\log N_\ell}$, so that coarser levels, which have
fewer coefficients and carry more signal, receive lower thresholds while
sharing the single noise scale $\widehat{\sigma}$.  Throughout, $c = 1.6$
with the natural logarithm, so that $\sqrt{1.6\log N}$ lies slightly below
the universal threshold $\sqrt{2\log N}$.  As
\citet{DJ1994,DonohoJohnstone1995} noted, the universal threshold, sometimes
called the ``panic'' threshold, tends to oversmooth finite-sample signals, which motivates smaller minimax or
adaptive thresholds ($c < 2$).  Fixing $c = 1.6$ is a practical compromise
below the universal value.  It reduces finite-sample oversmoothing and avoids
the additional circuit and sampling cost of data-driven threshold selection.

Any other data-independent constants enter the circuit in the same way.  Rules
whose threshold depends on the data through more than the finest-band energy,
such as SURE \citep{DonohoJohnstone1995} or empirical Bayes thresholds, are outside the family.  They would require further coherent computation and
are not considered here.

\begin{table}[t]
\centering
\caption{Threshold constants with $c=1.6$ (natural logarithm) at the sizes of
Section~\ref{sec:experiments}, with eight protected scaling coefficients.
The last column is the factor by which the polynomial degree grows relative
to the global rule, $t_{\rm G}^2/\min_\ell t_\ell^2$
(Section~\ref{sec:resources}), the minimum taken over the thresholded
levels.  For comparison, $\sqrt{2\log N}$ is 3.532 at $N=512$ and 3.723 at
$N=1024$.}
\label{tab:constants}
\small
\begin{tabular}{lcccc}
\toprule
Rule & $t_\ell$ & $N$ & smallest $t_\ell$ & degree factor\\
\midrule
Global    & $\sqrt{1.6\log N}$      & 512  & 3.159 & 1.00\\
Levelwise & $\sqrt{1.6\log N_\ell}$ & 512  & 1.824 & 3.00\\
Global    & $\sqrt{1.6\log N}$      & 1024 & 3.330 & 1.00\\
Levelwise & $\sqrt{1.6\log N_\ell}$ & 1024 & 1.824 & 3.33\\
\bottomrule
\end{tabular}
\end{table}

\subsection{Amplitude coordinates}
\label{sec:amp}

Assume $y\ne 0$ and let $A_y$ be a unitary that prepares the normalized
signal:
$$
A_y\ket{0}=\sum_{r=0}^{N-1}\frac{y_r}{\|y\|_2}\ket{r}.
$$
The unitary $V_y=WA_y$ therefore prepares the normalized wavelet
coefficients, $V_y\ket{0}=\sum_{i=0}^{N-1}a_i\ket{i}$, where
$a_i=d_i/\|y\|_2$.  We call $V_y$ the \emph{loader}, since one call writes all $N$
normalized coefficients into the amplitudes of one state.

The orthogonal projector onto the finest detail band is
$\Pi_F=\sum_{j\in F}\ket{j}\bra{j}$.  The squared norm of the projected state
is the fraction of the signal energy in the finest band:
$$
p_F=\|\Pi_F V_y\ket{0}\|_2^2
    =\bra{0}V_y^\dagger\Pi_FV_y\ket{0}
    =\sum_{j\in F}|a_j|^2.
$$
Equivalently, $p_F$ is the probability that a computational-basis
measurement of $V_y\ket{0}$ returns an index in $F$.  Finally, set
$$
\kappa_\ell=\frac{t_\ell^2}{M},\qquad\text{so that }\kappa_\ell=\frac{2\log N}{M}
\text{ for the universal threshold.}
$$

\begin{lemma}[Scale invariance]\label{lem:scale}
Assume $y\ne 0$ and $C\cap F=\varnothing$.  For $i\notin C$, the condition
$|d_i|>\lambda_{\ell(i)}$ is equivalent to $|a_i|^2>\kappa_{\ell(i)}p_F$.
For fixed $W$, $F$, $C$ and constants $(t_\ell)$, the mask is determined by
the normalized wavelet state $V_y\ket{0}$.
\end{lemma}

\begin{proof}
Since $d_j=\|y\|_2 a_j$, the squared threshold is
$\lambda_\ell^2=(t_\ell^2/M)\sum_{j\in F}|d_j|^2=\|y\|_2^2\,\kappa_\ell p_F$.
Also $|d_i|^2=\|y\|_2^2|a_i|^2$.  Dividing the squared comparison by
$\|y\|_2^2>0$ gives the equivalence.  The indices in $C$ are retained by
definition.
\end{proof}

So the keep/kill decision compares a coefficient's energy $|a_i|^2$
with one data-driven number, $p_F$, multiplied by a known level constant.
Set $m_i=1$ for $i\in C$ and $m_i=\ind\{|a_i|^2>\kappa_{\ell(i)}p_F\}$
otherwise.  The reconstruction in amplitude units is
\begin{equation}\label{eq:target}
W^\dagger\operatorname{diag}(m)\,V_y\ket{0}
=\frac{\widehat f}{\|y\|_2},
\qquad
P_{\rm keep}=\sum_i m_i|a_i|^2=\frac{\|\widehat f\|_2^2}{\|y\|_2^2}.
\end{equation}

Lemma~\ref{lem:scale} fails if the noise level is treated as known: with a
fixed $\sigma$ the threshold in amplitude units is $\sigma t_\ell/\|y\|_2$,
which requires $\|y\|_2$.  Estimating $\sigma$ from the same state makes the rule independent of the data norm.

\section{What one comparison can and cannot do}
\label{sec:nogo}

This section proves the two structural results.  The first explains why the
circuit must call the data loader many times.  The second explains why, among
rules of the same type, a single comparison can deliver only hard
thresholding.  Section~\ref{sec:smooth} then discusses the difficulty with
smooth shrinkage rules.

\subsection{One copy is not enough}

For a fixed binary mask $m$, the operators $K=\diag(m)$ and $I-K$ define the
keep and discard branches of a two-outcome quantum instrument.  The rules of Section~\ref{sec:problem} use a mask that depends on the input
state.  The next result shows that this dependence cannot be absorbed into
any fixed instrument acting on one copy.  The proof exhibits a coefficient that must be kept for one input and discarded
for another, although a fixed linear operation treats it the same way in both.

\begin{proposition}[No single-copy instrument]\label{prop:nogo}
Suppose that there is a detail index $j\notin F\cup C$ and an index $i\in F$
with $\kappa_{\ell(j)}>0$ and $\kappa_{J-1}<1$.  Then there is no completely
positive, trace-nonincreasing map $\mathcal E$, independent of the data, such
that for every unit vector $\psi$ in wavelet coordinates,
$\mathcal E(\psi\psi^\dagger)$ is a positive multiple of
$K(\psi)\psi\psi^\dagger K(\psi)$ with $K(\psi)=\diag(m(\psi))$ given by
Lemma~\ref{lem:scale}, the multiple being nonzero whenever $K(\psi)\psi\ne0$.
For the universal threshold in the standard layout with $M=N/2$ the
hypotheses hold whenever $N\ge16$ and at least one level other than the finest is
thresholded; they fail at $N=8$, where $\kappa=1.04$.
\end{proposition}
\begin{proof}
Let $\mathcal E(\omega)=\sum_k M_k\omega M_k^\dagger$ be a Kraus
representation.  For $\psi=\ket i$ we have $p_F=1$ and $|a_i|^2=1>\kappa_{J-1}$,
so $K(\ket i)=\diag(m(\ket i))$ keeps $i$ and discards any $j\notin C$.
Hence $\mathcal E(\ket i\!\bra i)=c_i\ket i\!\bra i$ for some $c_i>0$.
Because each $M_k\ket i\!\bra i M_k^\dagger$ is positive semidefinite and
sums to a rank-one multiple of $\ket i\!\bra i$, every $M_k\ket i$ is a
scalar multiple of $\ket i$; in particular, $\bra j M_k\ket i=0$ for all
$k$.

For $\psi=\ket j$ we have $p_F=0$, so $j$ is kept and
$\mathcal E(\ket j\!\bra j)$ is a nonzero multiple of $\ket j\!\bra j$; thus
$c:=\sum_k|\bra j M_k\ket j|^2>0$.  Now choose
$\psi=a_i\ket i+a_j\ket j$ with $a_i,a_j\ne 0$ and
$0<|a_j|^2<\kappa_{\ell(j)}|a_i|^2$ (possible since $\kappa_{\ell(j)}>0$).
Because $i\in F$ and $j\notin F\cup C$, we have $p_F=|a_i|^2$.  Since
$\kappa_{J-1}<1$, $|a_i|^2>\kappa_{J-1} p_F$, so $i$ is kept; since
$|a_j|^2<\kappa_{\ell(j)}p_F$, $j$ is discarded.  Therefore
$K(\psi)\psi=a_i\ket i$, so $\mathcal E(\psi\psi^\dagger)$ must be
proportional to $\ket i\!\bra i$ and must satisfy
$\bra j\mathcal E(\psi\psi^\dagger)\ket j=0$.  On the other hand, using
$\bra j M_k\ket i=0$,
$$
\bra j\mathcal E(\psi\psi^\dagger)\ket j
=\sum_k\bigl|a_i\bra j M_k\ket i+a_j\bra j M_k\ket j\bigr|^2
=|a_j|^2 c > 0,
$$
a contradiction.
\end{proof}

The proposition concerns one unknown copy.  It is not a complexity-theoretic
lower bound on the number of loader calls that a coherent algorithm
needs.  Since a fixed instrument on one copy cannot realize the rule, the input
model must include $A_y$ as a reusable
unitary.  The construction below uses it repeatedly within one coherent circuit, as
amplitude estimation does \citep{Brassard2002}.

\subsection{Only a step factors through one comparison}

The second result concerns the form of the rule.  Any rule of the family
\eqref{eq:estimator}, and more generally any rule that shrinks a coefficient
according to its size relative to the estimated threshold, has the form
$m_i=\phi(\varrho_i)$ with
$$
\varrho_i=\frac{|d_i|^2}{\lambda_{\ell(i)}^2}=\frac{|a_i|^2}{\kappa_{\ell(i)}p_F}.
$$
Soft thresholding has $\phi(\varrho)=(1-\varrho^{-1/2})_+$, the nonnegative
garrote $\phi(\varrho)=(1-\varrho^{-1})_+$, and hard thresholding
$\phi(\varrho)=\ind\{\varrho>1\}$.  The threshold block of
Section~\ref{sec:construction} delivers the \emph{difference}
$|a_i|^2-\kappa_{\ell(i)}p_F$, not the ratio.

\begin{proposition}[Hard thresholding is the single-comparison rule]
\label{prop:unique}
Fix a detail index $i\notin F\cup C$ with $\kappa:=\kappa_{\ell(i)}>0$, and a
function $\phi:(0,\infty)\to[0,1]$.  Assume there is at least one index
$f_0\in F$ and at least one index $r_0\notin F\cup\{i\}$ (such as a scaling
index in $C$).  Suppose that there is a function $\psi$ on $\mathbb R$ such
that
$$
\phi\!\left(\frac{|a_i|^2}{\kappa p_F}\right)=\psi\bigl(|a_i|^2-\kappa p_F\bigr)
$$
for every unit vector $a$ with $a_i\ne0$ and $p_F>0$.  Then $\phi$ is
constant on $(0,1)$ and constant on $(1,\infty)$.  If, in addition,
$$
\lim_{\varrho\downarrow 0}\phi(\varrho)=0,\qquad
\lim_{\varrho\to\infty}\phi(\varrho)=1,\qquad
\phi(1)=0,
$$
then $\phi(\varrho)=\ind\{\varrho>1\}$ for every $\varrho>0$.
Thus hard thresholding is the unique ratio-based mask satisfying
these conditions that factors through the single comparison.
\end{proposition}
\begin{proof}
Write $x=|a_i|^2$ and $q=\kappa p_F$.  For any $x>0$ and $p_F>0$ with
$x+p_F\le 1$, we can define a unit vector $a$ by setting $a_i=\sqrt x$,
$a_{f_0}=\sqrt{p_F}$, $a_{r_0}=\sqrt{1-x-p_F}$, and $a_k=0$ otherwise; this
vector satisfies $|a_i|^2=x$, $p_F=\sum_{j\in F}|a_j|^2$ (provided
$f_0\notin\{i,r_0\}$, or by placing the remaining mass on a scaling index
outside $F\cup\{i\}$), and $\|a\|_2=1$.

Fix $\varrho>1$.  For any $\beta>0$, the unique solution to $x-q=\beta$ and
$x/q=\varrho$ is $q=\beta/(\varrho-1)$ and $x=\varrho q$.  The feasibility
condition $x+p_F\le 1$ is equivalent to
$\beta(\varrho+1/\kappa)/(\varrho-1)\le 1$, i.e.,
$\beta\le(\varrho-1)/(\varrho+1/\kappa)$.  Given any $\varrho_1,\varrho_2>1$,
choose $\beta>0$ smaller than both bounds; then
$\phi(\varrho_1)=\psi(\beta)=\phi(\varrho_2)$.

Similarly, fix $0<\varrho<1$.  For any $\beta<0$, the unique solution to
$x-q=\beta$ and $x/q=\varrho$ is $q=|\beta|/(1-\varrho)$ and $x=\varrho q$.
Here $x+p_F=|\beta|(\varrho+1/\kappa)/(1-\varrho)\le 1$ holds for all
sufficiently small $|\beta|>0$.  Given any $\varrho_1,\varrho_2\in(0,1)$,
choose $\beta<0$ with $|\beta|$ small enough for both; then
$\phi(\varrho_1)=\psi(\beta)=\phi(\varrho_2)$.

The two endpoint limits identify the constant on $(0,1)$ as $0$ and the
constant on $(1,\infty)$ as $1$.  The convention $\phi(1)=0$ discards ties,
as in the strict inequality in \eqref{eq:estimator}.
\end{proof}

The argument applies verbatim to any fixed affine combination
$u|a_i|^2-vq+w$ with $u,v>0$ in place of the difference, so a function of one such comparison can only be a step in $\varrho$.

\subsection{Why smooth shrinkage resists full coherence}
\label{sec:smooth}

Write $x_i=|a_i|^2$ and $q=\kappa_{\ell(i)}p_F$, so that every rule of ratio
type is $m_i=\phi(x_i/q)$.  Soft thresholding, firm shrinkage
\citep{GaoBruce1997}, the nonnegative garrote, and Bayes rules whose slab
scale is proportional to $\widehat\sigma$ (posterior means and medians) all
have $\phi$ nonconstant above the threshold.  By Lemma~\ref{lem:scale} each of
them is still a function of the normalized state alone, so a signal-in, signal-out version is not excluded on statistical grounds.  The
difficulty is computational, because the rule has two data-dependent arguments
and one block encoding delivers only one.

\paragraph{One operator, one argument.}  A QSVT circuit applies a univariate
polynomial to the eigenvalues of one block-encoded Hermitian operator.  The
loader gives access to two commuting diagonal operators,
$X=\diag(x_i)$ and $qI$, and the table~\eqref{eq:gtable} can encode any fixed
combination $uX-vqI+wI$ with one loader pair.  By
Proposition~\ref{prop:unique}, a function of any such combination is a step in
$\varrho$.  For example, soft thresholding gives weight $1/2$ at
$\varrho=4$ and $2/3$ at $\varrho=9$, but the pairs $(x,q)=(4q,q)$ and
$(9q',q')$ with $q'=3q/8$ have the same difference $3q$, so any function of the
difference gives them the same weight.

\paragraph{Bivariate functional calculus.}  Because $X$ and $qI$ commute, the
operator $\phi(X/q)$ is well defined, and one may try to approximate
$(x,q)\mapsto\phi(x/q)$ by a bivariate polynomial on $x\in[0,1]$,
$q\in[\kappa_{\min}p_{\min},\kappa_{\max}]$.  Monomials $x^aq^b$ come from
products of block encodings and polynomials from linear combinations of
unitaries, but each product multiplies subnormalizations (the scaling
factors $L$ needed to embed operators inside unitaries) and each
combination divides by the $\ell_1$ norm of its coefficients, so the success
probability decays with the size of the expansion.  Multivariable quantum
signal processing \citep{RossiChuang2022} avoids part of this overhead, but
which bivariate polynomials it can realize is not fully characterized.  For
fixed $q$, the function $x\mapsto\phi(x/q)$ varies on the scale $q$ near the
cutoff.  A bivariate approximation must resolve this variation in $x$ over the
full design range of $q$.  Whether such an approximation can reduce the
polynomial degree or the loader-query cost remains open.

\paragraph{Coherent division.}  One may instead write estimates of $p_F$ and
of each $x_i$ into registers by amplitude estimation, the latter controlled on
the index register, compute $\phi(x_i/q)$ by reversible arithmetic, and rotate
an ancilla.  This needs of order $1/\tau$ loader calls for precision $\tau$
on the scale of the cutoff, $q\sim\log N/N$.  The estimation registers stay
entangled with $i$ unless they are uncomputed, and the estimation errors enter
the weights.  The amplitude-estimation route of Remark~\ref{rem:gap} meets the same
obstacle.

\paragraph{Importing the scale.}  If $\sigma$ and $\|y\|_2$ are supplied, $q$
becomes a known constant and $\phi(x/q)$ is a univariate function of $x$, or
of the amplitude $a_i$ itself.  Any smooth rule is then a single QSVT
polynomial, as in the coherent BAMS construction \citep{FullQBAMS2026} and the
imported-scale variant of Section~\ref{sec:price}.  This is the natural route
for smooth rules when that classical input is acceptable, but it is the input excluded in
Section~\ref{sec:intro}.

We do not claim that smooth shrinkage is impossible in the fully coherent
model, but every route we know either changes the input model or replaces one
univariate polynomial by a bivariate synthesis or by coherent arithmetic.  Hard thresholding is the only ratio rule that avoids all three, because the sign of a
difference does not change under rescaling.  The implemented mask
$\widetilde m_i$ is smooth as well, but as a function of the difference.  It is
a smoothed step, and its transition width relative to the threshold is
controlled only at the design floor (Definition~\ref{def:design}).  The same distinction applies to Bayesian rules.  A posterior-probability rule under a
spike-and-slab prior whose slab scale is specified in units of the noise is a
hard threshold at a constant multiple of $\widehat\sigma$, and so fits the
construction, while the posterior mean and median are smooth and do not.

\section{Construction}
\label{sec:construction}

The construction has three steps.  It first
builds a circuit, the threshold block, that computes for every coefficient at
once a signed score that measures how far the coefficient's energy lies above or
below its cutoff.  It then passes that score through a fixed polynomial that
is close to $+1$ for positive scores and close to $-1$ for negative ones,
which turns the score into a weight close to one (keep) or close to zero
(discard).  The last step verifies that the resulting weighting is a valid quantum operation
and bound how far it can be from exact hard thresholding.

\subsection{A direct threshold block}

The block uses three registers: an \emph{index register} $I$ ($J$ qubits) that
holds the coordinate currently under test, a \emph{work register} $R$ ($J$
qubits) on which the loader runs, and a single \emph{rotation qubit} $t$.  We
reserve the letter $i$ for the coordinate being tested, which labels a basis
state of $I$, and $j$ for the summation index of the work register.

Preparing the work register with $V_y$ and un-preparing it with $V_y^\dagger$
weights a controlled rotation on $t$ by $|a_j|^2$, the probability that the
loaded state sits at index $j$.  The block therefore computes an expectation,
$\sum_j|a_j|^2g(i,j)$, of a fixed table $g$ under the distribution
$(|a_j|^2)_j$.  The equality test $i=j$ selects the coefficient's own energy
$|a_i|^2$, membership $j\in F$ contributes the finest-band energy $p_F$
weighted by the level constant of $i$, and a constant shift contributes $\eta$.

Fix a shift $\eta\ge0$, let $\kappa_{\max}=\max_\ell\kappa_\ell$,
and set the subnormalization $L=\max(1,\kappa_{\max}+\eta)$ so that all
entries lie in $[-1,1]$.  Define the real table
\begin{equation}\label{eq:gtable}
g(i,j)=\frac{\ind\{i=j\}-\kappa_{\ell(i)}\,\ind\{j\in F\}-\eta}{L}\in[-1,1].
\end{equation}
For fixed level $\ell(i)$ it takes four values, determined by the predicates
$i=j$ and $j\in F$, and it depends only on $N$, $M$, $(t_\ell)$ and $\eta$.
Let
$$
D_g=\sum_{i,j}\ket{i,j}\!\bra{i,j}_{IR}\otimes
\begin{pmatrix}g(i,j)&\sqrt{1-g(i,j)^2}\\[2pt]\sqrt{1-g(i,j)^2}&-g(i,j)\end{pmatrix}_t,
\qquad
U_B=(I_I\otimes V_{y}^\dagger\otimes I_t)\,D_g\,(I_I\otimes V_y\otimes I_t),
$$
with $V_y$ acting on $R$.  By the next proposition, the threshold block evaluates a test statistic in
superposition.  For every coordinate $i$ at once it delivers the signed gap $\beta_i$, scaled to lie in $[-1,1]$, with
$\beta_i>0$ exactly when $|d_i|>\lambda_{\ell(i)}$ (for $\eta=0$).

\begin{proposition}[Threshold block]\label{prop:block}
$U_B$ is a Hermitian involution ($U_B^\dagger=U_B$ and $U_B^2=I$).  With
$\Pi=\ket{0}\!\bra{0}_R\otimes\ket0\!\bra0_t$,
$$
(I\otimes\Pi)\,U_B\,(I\otimes\Pi)=B\otimes\Pi,
\qquad
B=\diag(\beta_0,\ldots,\beta_{N-1}),
\qquad
\beta_i=\frac{|a_i|^2-\kappa_{\ell(i)}p_F-\eta}{L}.
$$
This holds for real orthogonal and for complex unitary $W$, for any
predicate-computable band $F$ and any level constants.
\end{proposition}
\begin{proof}
Each $2\times2$ block of $D_g$ is real symmetric with square $I$, so $D_g$ is
a Hermitian involution.  Conjugation by the unitary $I_I\otimes V_y\otimes I_t$
preserves both properties.  For fixed $i$ and $i'$,
$$
\bra{i,0_R,0_t}U_B\ket{i',0_R,0_t}
=\sum_{j,j'} a_j^* a_{j'}
\bra{i,j,0_t}D_g\ket{i',j',0_t}
=\delta_{i,i'}\sum_j |a_j|^2 g(i,j).
$$
Using $\sum_j|a_j|^2=1$, $\sum_j|a_j|^2\ind\{i=j\}=|a_i|^2$, and
$\sum_j|a_j|^2\ind\{j\in F\}=p_F$, we obtain
$\sum_j|a_j|^2 g(i,j)=(|a_i|^2-\kappa_{\ell(i)}p_F-\eta)/L=\beta_i$.
Hence $(I\otimes\Pi)U_B(I\otimes\Pi)=B\otimes\Pi$.
\end{proof}

\paragraph{Gate-level form of $D_g$.}  The predicate $j\in F$ is a single
qubit of $R$ in the standard layout and a reversible predicate otherwise.
The predicate $i=j$ is computed into a flag $e$ by $J$ CNOTs from $I$ into
$R$ (which overwrites $R$ with the bitwise XOR $i\oplus j$), a zero test on
$R$, and the inverse CNOTs.  The $2\times2$ reflection matrix in $D_g$ is
implemented as $R_y(2\arccos g)Z$ on $t$, uniformly controlled by
$(e,\,j\in F)$ to select one of four constant angles.  For level-dependent
constants the rotation is also controlled by a level register holding
$\ell(i)$, computed from $I$ by a priority encoder (which locates the most
significant $1$-bit of $i$, and so returns $\ell$ for $2^\ell\le i<2^{\ell+1}$) once before the QSVT sequence and uncomputed after it.  This is possible because every operation in the sequence is
diagonal in $I$.  The rotation then selects one of $4(J-\ell_0)$ constant angles.
Uncomputing $e$ returns the flag to $\ket0$ and completes $D_g$.  Each call to
$U_B$ uses one $V_y$ and one $V_y^\dagger$, whatever the constants.  This
direct form improves on a three-term linear combination of reflections, which
needs four loader calls for the same normalization.

\paragraph{The exact rule and the implemented rule.}  The \emph{exact}
rule uses the binary mask $m_i\in\{0,1\}$ of \eqref{eq:estimator}.  A circuit
cannot form a discontinuous step exactly.  It applies a \emph{smooth} weight
$$
\widetilde m_i=\tfrac12\bigl(1+P_d(\beta_i)\bigr)\in[0,1]
$$
to each detail coefficient, and the fixed weight $1$ to every coarse
coefficient.  When $|\beta_i|\ge\gamma$, a design margin, the polynomial
$P_d$ is within $\delta$ of $\pm1$, so $\widetilde m_i$ is within $\delta/2$
of $0$ or $1$ and the two rules agree to that accuracy.  Only coefficients in
the transition band $|\beta_i|<\gamma$ are treated softly.  A coefficient
exactly at the threshold receives weight $\tfrac12$ under the centered design;
under the one-sided design ($\eta>0$) it receives weight at most $\delta/2$.
So the implemented estimator is a smoothed hard threshold, and its band width is part of its definition.

\subsection{Polynomial mask and Kraus operator}

Let $P_d$ be an odd real polynomial of degree $d$ with $|P_d(x)|\le1$ on
$[-1,1]$.  (The scalar $d$ always denotes this degree; the wavelet
coefficients appear only as the vector $d=Wy$ and its entries $d_i$.)
Because $U_B$ is a Hermitian unitary block encoding of the Hermitian $B$,
QSVT with $d$ calls to $U_B$, one signal qubit and projector-controlled phases
implements $P_d(B)+iQ_d(B)$ for a companion polynomial $Q_d$
\citep{GSLW2019,LowChuang2019}.  Averaging the circuits for the phase
sequences $\Phi$ and $-\Phi$ removes $Q_d$.  A three-term linear combination
of unitaries (LCU) with weights $(\tfrac12,\tfrac14,\tfrac14)$ on
$\{I,U_\Phi,U_{-\Phi}\}$ then block-encodes
\begin{equation}\label{eq:mask}
\widetilde K=\tfrac12\bigl(I+P_d(B)\bigr)=\diag(\widetilde m_i),\qquad
\widetilde m_i=\tfrac12\bigl(1+P_d(\beta_i)\bigr)\in[0,1].
\end{equation}
The scaling coefficients bypass the mask: the whole block is controlled on the
predicate $i\notin C$, so $\widetilde m_i=1$ for $i\in C$.  The phases $\Phi$
depend only on the design of Definition~\ref{def:design}, not on the data,
so they are computed once for each design and can be tabulated.

\begin{proposition}[Kraus interpretation]\label{prop:kraus}
Let $S$ be all ancillas of the mask circuit and $U_K$ the resulting unitary
on $I\otimes S$.  Under exact QSVT parity/phase cancellation so that $U_K$
block-encodes $\widetilde K=\diag(\widetilde m_i)$ with
$\widetilde m_i\in[0,1]$, the map
$\omega\mapsto\bra{0_S}U_K(\omega\otimes\ket{0_S}\!\bra{0_S})U_K^\dagger\ket{0_S}
=\widetilde K\omega\widetilde K^\dagger$
is the success branch of a quantum instrument.  The remaining ancilla
outcomes complete it to a CPTP map.  One two-outcome completion is
$\bigl(\widetilde K,(I-\widetilde K^\dagger\widetilde K)^{1/2}\bigr)$.
For a $\{0,1\}$-valued mask, this reduces to the hard-threshold instrument
$\{\diag(m),I-\diag(m)\}$.
\end{proposition}
\begin{proof}
The first statement is the definition of a block encoding together with
unitarity of $U_K$.  Since $0\le\widetilde m_i\le1$,
$I-\widetilde K^\dagger\widetilde K\succeq0$ and the pair is a valid Kraus
pair.  If $\widetilde m_i\in\{0,1\}$, then $(I-\widetilde K^2)^{1/2}=I-\widetilde K$.
\end{proof}

The attenuation factors $\widetilde m_i$ are of the type used in the CPTP shrinkage framework of
\citet{Vidakovic2025}.  There they are computed classically and loaded, and
here the circuit generates them from the encoded data.

\subsection{A data-independent polynomial}

If $P_d$ were tuned to the observed gaps $\beta_i$, the procedure would use
classical information about the coefficients.  For this reason we fix $P_d$ before
seeing any data, by deciding in advance how wide the uncertain region around
the threshold may be, relative to the threshold itself.  A statistician may
think of it as choosing the width of an indifference zone before the
experiment is run.

\begin{definition}[Design rule]\label{def:design}
Fix a relative band width $\rho>0$, a design floor $p_{\min}\in(0,1)$ and an
accuracy $\delta\in(0,1)$.  Let $\kappa_{\min}$ be the smallest $\kappa_\ell$ over the
levels with $\kappa_\ell>0$ and set $h=\rho\kappa_{\min}p_{\min}/2$.  The
\emph{centered band}, which is the default, takes $\eta=0$,
$L=\max(1,\kappa_{\max})$ and $\gamma=h/L$; for a coefficient at level $\ell$
its transition region in $|a_i|^2$ is $(\kappa_\ell p_F-h,\kappa_\ell p_F+h)$.
The \emph{one-sided band} takes $\eta=h$, $L=\max(1,\kappa_{\max}+h)$ and
$\gamma=h/L$; its transition region is $(\kappa_\ell p_F,\kappa_\ell p_F+2h)$,
so that every coefficient at or below its threshold receives weight at most
$\delta/2$.  In either case, choose $P_d$ odd with $|P_d|\le1$ on $[-1,1]$ and
$|P_d(x)-\sgn x|\le\delta$ for $|x|\ge\gamma$.
\end{definition}

A level with $\kappa_\ell=0$ keeps all its nonzero coefficients under the hard rule.  This happens for
the levelwise constants at $\ell=0$, where $\log N_0=0$.  Such a level bypasses the mask in the
same way as $C$, with weight one, and in what follows it is counted in $C$ when the mask is
applied.

Whenever $p_F\ge p_{\min}$, the width of the transition region relative to the
threshold is at most $\rho$ at the level with the smallest constant, and
smaller at the other levels.  The rule depends only on
$(N,M,(t_\ell),\rho,p_{\min},\delta)$.  A natural choice ties $p_{\min}$ to
the largest signal-to-noise ratio the circuit is designed for.  For a power
signal-to-noise ratio $s=\|f\|^2/(N\sigma^2)$, the expected total energy is
$N(s+1)\sigma^2$, and when the finest band is noise dominated its expected
energy is $M\sigma^2$, so that $p_F\approx 1/(2(s+1))$.  Our experiments use
$p_{\min}=1/32$, which leaves a factor of two of slack at $s=7$.  The
Donoho--Johnstone experiments have $s=25$, for which $p_F\approx1/52$ is below this floor.
Section~\ref{sec:setup} explains how the numerical masks deal with that.

\begin{proposition}[Reconstruction error]\label{prop:error}
Let $\widetilde f=\|y\|_2 W^\dagger\widetilde K V_y\ket0$ be the quantum
reconstruction in data units.  Let $\mathcal B=\{i\notin C:|\beta_i|<\gamma\}$
be the transition set.  Under the centered rule ($\eta=0$),
$$
\frac{\|\widetilde f-\widehat f\|_2^2}{\|y\|_2^2}
=\sum_i|a_i|^2(\widetilde m_i-m_i)^2
\le\frac{\delta^2}{4}+\sum_{i\in\mathcal B}|a_i|^2 .
$$
Under the one-sided rule ($\eta=h$), the same bound holds against the
original hard mask $m_i$ with $\mathcal B$ replaced by
$\mathcal B_{\rm os}=\{i\notin C:0<|a_i|^2-\kappa_{\ell(i)}p_F<2h\}$.
\end{proposition}
\begin{proof}
The equality holds because $W$ is unitary.  For the centered rule, outside
$\mathcal B$, $|P_d(\beta_i)-\sgn\beta_i|\le\delta$ and $\sgn\beta_i=2m_i-1$,
so $|\widetilde m_i-m_i|\le\delta/2$.  Inside $\mathcal B$,
$|\widetilde m_i-m_i|\le 1$.  Using $\sum_i|a_i|^2=1$ yields the bound.

For the one-sided rule, $\eta=h$ and $\gamma=h/L$, so any detail
coefficient with $|a_i|^2\le\kappa_{\ell(i)}p_F$ satisfies
$\beta_i\le-\gamma$ and receives weight $\widetilde m_i\le\delta/2$ (matching
$m_i=0$ within $\delta/2$).  Any detail coefficient with
$|a_i|^2\ge\kappa_{\ell(i)}p_F+2h$ satisfies $\beta_i\ge\gamma$ and receives
weight $\widetilde m_i\ge 1-\delta/2$ (matching $m_i=1$ within $\delta/2$).
Hence $|\widetilde m_i-m_i|\le\delta/2$ outside $\mathcal B_{\rm os}$, and
the same sum-of-squares argument applies.
\end{proof}

These bounds are for attenuation and do not guarantee exact sparsity. Under the centered design a coefficient exactly at the cutoff
receives weight $1/2$, while the hard rule gives it $0$.

\section{Reconstruction and signed readout}
\label{sec:readout}

The mask produces the denoised signal as a quantum state.  If that state is passed to another quantum routine, no readout is needed.  If
numerical values are wanted, repeated runs of the circuit give a sample from a multinomial
distribution whose cell probabilities are the squared reconstructed values.
These probabilities carry no signs, so we add a reference branch whose
interference with the output converts sign information into a difference of
two frequencies.

Write $S$ for the ancilla register that the mask circuit uses: the work
register $R$, the flag $e$, the rotation qubit $t$, the QSVT signal qubit and
the two LCU qubits, $J+5$ qubits in all (plus the level register for levelwise
constants).  A run \emph{succeeds} when a measurement of $S$ returns the
all-zero string, written $S=0$.

\begin{figure}[t]
\centering
\resizebox{\textwidth}{!}{\begin{tikzpicture}[x=1cm,y=1cm]
\node[labelc,anchor=west,font=\small\bfseries] at (-.25,.64) {(a) Denoising with signed readout};
\node[labelc,anchor=east] at (-.14,0) {$q_{\rm ref}:\ \ket{+}$};
\node[labelc,anchor=east] at (-.14,-.8) {$I:\ \ket{0^J}$};
\node[labelc,anchor=east] at (-.14,-1.6) {$S:\ \ket{0\cdots0}$};
\draw[wire] (0,0)--(12.9,0);\draw[wire] (0,-.8)--(12.9,-.8);\draw[wire] (0,-1.6)--(12.9,-1.6);
\node[gate] at (1.0,-.8) {$A_y$};
\node[gate] at (2.0,-.8) {$W$};
\node[multi,minimum height=15mm,minimum width=32mm] at (5.0,-1.2) {$U_K$\\[-1pt]{\scriptsize QSVT$(U_B)$ + LCU, bypass on $C$}};
\node[gate] at (8.2,-.8) {$W^\dagger$};
\node[gate,fill=gray!10] at (9.5,-.8) {$H^{\otimes J}$};
\draw[wire] (1.0,0)--(1.0,-.45); \fill (1.0,0) circle (2pt);
\draw[wire] (8.2,0)--(8.2,-.45); \fill (8.2,0) circle (2pt);
\draw[wire] (2.0,0)--(2.0,-.45); \fill (2.0,0) circle (2pt);
\draw[wire] (5.0,0)--(5.0,-.45); \fill (5.0,0) circle (2pt);
\draw[wire] (9.5,0)--(9.5,-.45); \draw[fill=white] (9.5,0) circle (2pt);
\node[gate] at (10.9,0) {$H$};
\foreach \wirey in {0,-0.8,-1.6} {
  \begin{scope}[shift={(12.2,\wirey)}]
    \node[gate, minimum width=5.5mm, minimum height=4.5mm,
          inner sep=0pt] at (0,0) {};
    \draw (-1.3mm,-0.5mm)
      arc[start angle=155, end angle=25, radius=1.43mm];
    \draw[->] (0mm,-1.1mm) -- (1.0mm,1.0mm);
  \end{scope}
}
\node[labelc,anchor=west,font=\small\bfseries] at (-.25,-2.55) {(b) One call of the threshold block $U_B$};
\begin{scope}[yshift=-2.8mm]
  \node[labelc,anchor=east] at (-.14,-3.15) {$I:\ \ket{i}$};
  \node[labelc,anchor=east] at (-.14,-3.85) {$R:\ \ket{0^J}$};
  \node[labelc,anchor=east] at (-.14,-4.55) {$e,t:\ \ket{00}$};
  \foreach \row in {-3.15,-3.85,-4.55} {\draw[wire] (0,\row)--(10.5,\row);}
  \node[gate] at (1.2,-3.85) {$V_y$};
  \node[multi,minimum height=22mm,minimum width=52mm] at (5.2,-3.85)
    {$D_g$:\ \ compute $e=[i=j]$;\\ rotate $t$ by $R_y(2\arccos g)Z$\\ selected by $(e,\ j\in F,\ \ell(i))$;\ uncompute $e$};
  \node[gate] at (9.3,-3.85) {$V_y^\dagger$};
  \node[labelc,anchor=west] at (10.55,-4.2) {$\bra{0_R0_e0_t}$};
\end{scope}
\end{tikzpicture}}
\caption{Register-level circuit.  (a) The reference qubit controls the
signal path (filled dots, branch 1) or the uniform reference preparation (open dot, branch 0).
$S$ collects $R$, $e$, $t$, the QSVT signal qubit and two LCU qubits.  The
only measurement is the final one; success is heralded by the all-zero
outcome of $S$.  Controlled loaders on the signal branch add control depth
relative to the unreferenced denoiser.  (b) The threshold block of
Proposition~\ref{prop:block}.  The rotation constants depend only on $N$,
$M$, $(t_\ell)$ and $\eta$; the control by the level $\ell(i)$ is needed
only for level-dependent constants.}
\label{fig:circuit}
\end{figure}
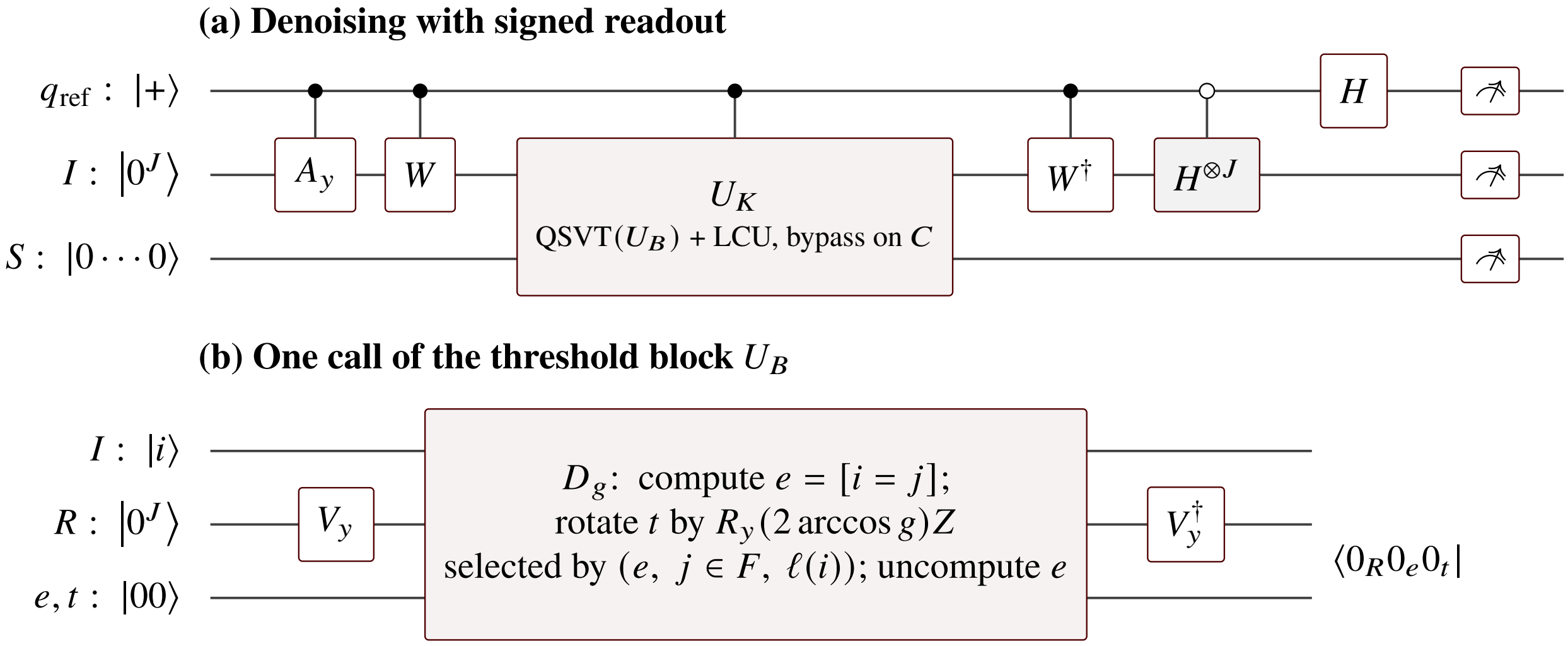

\paragraph{How to read Figure~\ref{fig:circuit}.}  Panel~(b) shows one call of
the threshold block in isolation.  The loader $V_y$ fills the work register, and the box $D_g$ computes the equality flag $e=[i=j]$ and rotates $t$ by an angle
selected by $(e,\,j\in F)$ and, for levelwise constants, by $\ell(i)$.  Then $V_y^\dagger$ is applied, and projecting the work register, flag and rotation
qubit onto $\bra{0_R0_e0_t}$ leaves the diagonal entry $\beta_i$ on the index
register.  Panel~(a) is the full denoiser built from many such calls: $A_y$
and $W$ prepare the coefficients, $U_K$ applies the smooth mask
$\widetilde K$, $W^\dagger$ transforms back, and the reference qubit on the
top wire supplies the interference needed to read off signs.

Applying $W^\dagger$ after $U_K$ and keeping the all-zero ancilla outcome gives
the unnormalized vector $u:=\widetilde f/\|y\|_2$ (cf.~\eqref{eq:target}),
with success probability $\|u\|_2^2=\sum_i|a_i|^2\widetilde m_i^2$, close to
$P_{\rm keep}$.  For signs, add a reference qubit in $\ket+$.  Controlled on
it, run the signal path on branch 1 and prepare $\ket{v}=H^{\otimes J}\ket0$
with idle ancillas on branch 0.  Then apply a Hadamard to the reference qubit
and measure everything.  The reference vector $v$ has all entries equal to
$N^{-1/2}$, and the two outcomes of the reference qubit record
$|u_r+v_r|^2$ and $|u_r-v_r|^2$, whose difference is linear in $u_r$ and keeps its sign.

\begin{proposition}[Signed readout]\label{prop:readout}
Let $p_{\pm,r}$ be the joint probabilities of reference outcome $0/1$,
all-zero ancillas and index $r$.  Then $p_{\pm,r}=|u_r\pm v_r|^2/4$ with
$v_r=N^{-1/2}$, and
$$
\operatorname{Re}u_r=\sqrt N\,(p_{+,r}-p_{-,r}).
$$
Let $\widehat u_r=\sqrt N(n_{+,r}-n_{-,r})/T$ be the estimate from $T$ shots
with counts $n_{\pm,r}$.  It is unbiased, and for real $u_r$, in data units,
$$
\Var\bigl(\|y\|_2\widehat u_r\bigr)=\frac{\|y\|_2^2}{T}
\Bigl[\frac{N|u_r|^2+1}{2}-|u_r|^2\Bigr].
$$
\end{proposition}
\begin{proof}
The amplitudes after the Hadamard are $(v_r\pm u_r)/2$ on the zero-ancilla
subspace, which gives $p_{\pm,r}=|u_r\pm v_r|^2/4$ and hence
$p_{+,r}-p_{-,r}=\operatorname{Re}(u_r v_r^*)=\operatorname{Re}u_r/\sqrt N$
for real $v_r=N^{-1/2}$.  The difference of two multinomial cell frequencies
has mean $p_{+,r}-p_{-,r}$ and variance
$[p_{+,r}+p_{-,r}-(p_{+,r}-p_{-,r})^2]/T$, with
$p_{+,r}+p_{-,r}=(|u_r|^2+1/N)/2$.  Multiplying the difference of the two
frequencies by $\sqrt N\|y\|_2$ scales the variance by $N\|y\|_2^2$, giving
$\frac{\|y\|_2^2}{T}[\frac{N|u_r|^2+1}{2}-|u_r|^2]$.
\end{proof}

Both frequencies are taken over \emph{all} shots.  The denominator is the
total shot count $T$, not the number of heralded successes, and the zero
outcome on $S$ guarantees that the amplitudes being compared are the denoised
ones.  For complex $W$, a second run with reference $i\ket v$ gives
$\operatorname{Im}u_r$.  Data units require $\|y\|_2$, a property of the data
fixed when $A_y$ is built, and the threshold circuit does not use it.

When the reconstruction is spread over the coordinates, so that $|u_r|^2$ is
of order $1/N$, each coordinate has standard deviation about $\|y\|_2/\sqrt T$.
Since $\E\|y\|_2^2=N(s+1)\sigma^2$, a per-coordinate precision $\tau$ needs
\begin{equation}\label{eq:shots}
T\approx\frac{N(s+1)\sigma^2}{\tau^2}
\end{equation}
shots, up to a logarithmic factor if the precision is to hold simultaneously
for all coordinates.  At $N=128$, $s=7$ and $\tau=0.1\sigma$ this is about
$10^5$ shots.  An output consumed by another quantum routine needs no such
readout.

\section{Circuit and resources}
\label{sec:resources}

This section counts the resources of the circuit.  The width grows only
logarithmically in $N$.  The main cost is the degree of the sign polynomial,
because each unit of degree costs four loader calls per
execution, two in each QSVT branch.  The cutoff $\kappa p_F$ shrinks
as $N$ grows, and separating coefficients just above it from those just below
it requires an increasingly sharp polynomial.

\paragraph{Qubits.}  The index register uses $J=\log_2N$ qubits.  The mask circuit
adds $R$ ($J$), the flag $e$, the rotation qubit $t$, one QSVT signal qubit
and two LCU qubits.  The total is $2J+5=2\log_2N+5$ for the global rule.  Signed readout adds one reference
qubit.  Level-dependent constants add at most $\lceil\log_2(J+1)\rceil$ qubits for the level
register, which holds one of the levels or the label of $C$.  Scratch for multi-controlled gates is not
counted; it is zero with ancilla-free decompositions.

\paragraph{Three separate costs.}  We count three quantities separately. First, \emph{loader calls per execution}:
the mask makes $d$ calls to $U_B$ in each of the two QSVT branches of the
LCU, each call using one $V_y$ and one $V_y^\dagger$, which together with the
initial preparation yields $4d+1$ loader calls per execution, all controlled
when the reference branch is used.  This is the cost of the implementation given here.  We do not
claim that it is the smallest possible.  Second, \emph{repetitions per heralded
success}: an execution succeeds with probability
$P_{\rm succ}=\sum_i|a_i|^2\widetilde m_i^2\approx P_{\rm keep}$, so
preparing one copy of the denoised state takes $1/P_{\rm succ}$ executions
on average, or $O(P_{\rm succ}^{-1/2})$ with fixed-point amplitude
amplification \citep{YoderLowChuang2014}.  Third, \emph{shots for signed
readout}: each shot is one execution, and the required number of shots is
governed by \eqref{eq:shots}, independently of the polynomial degree.

\paragraph{Degree.}  An odd $\delta$-approximation of $\sgn$ on $|x|\ge\gamma$
exists with $d=O(\gamma^{-1}\log\delta^{-1})$ \citep{GSLW2019}.  Under
Definition~\ref{def:design} with $\kappa_{\max}\le1$,
$$
d=O\!\left(\frac{1}{\rho\,\kappa_{\min}\,p_{\min}}\log\frac1\delta\right)
=O\!\left(\frac{M}{\rho\,p_{\min}\min_\ell t_\ell^2}\log\frac1\delta\right).
$$
For $M=N/2$ and fixed $\rho$, $p_{\min}$, and $\delta$, the global
cutoff has $t_\ell^2=c\log N$ at every level and hence
$d=O(N/\log N)$.  For the levelwise cutoff,
$\min_\ell t_\ell^2=c\log N_{\min}$, where $N_{\min}$ is the size
of the smallest detail band with a positive cutoff.  If $N_{\min}$ is held fixed
as $N$ grows, as in the design with an eight-coefficient smallest
band, the bound is $d=O(N)$.  The degree is driven by the smallest threshold
constant, which gives the factors in the last column of
Table~\ref{tab:constants}.  With a generic loader of cost $\Theta(N)$, the
gate count per execution is of order $N^2/\log N$.  A structured loader, for
example one supplied by an upstream quantum process, removes the factor $N$.

Table~\ref{tab:resources} illustrates the energy-based design
($\rho=0.2$, $p_{\min}=1/32$, $\delta=10^{-3}$).  Its degrees are computed
from the reference design in Appendix~\ref{app:poly}.  Because $c=1.6$ with
the natural logarithm produces a lower cutoff than $c=2$, its transition
margin $\gamma$ is smaller by a factor of $0.8$ (for $N\ge16$) and its
polynomial degree is correspondingly higher by roughly $25\%$.  The
experiments of Section~\ref{sec:experiments} report the actual degrees of
their global and levelwise masks, which exceed Table~\ref{tab:resources}
when $p_F$ is below the design floor (Section~\ref{sec:setup}).

\begin{table}[t]
\centering
\caption{Resources under the reference energy-based design ($\rho=0.2$,
$p_{\min}=1/32$, $\delta=10^{-3}$, centered band, constants
$t=\sqrt{c\log N}$ with natural logarithm; the column ``$d$, global'' uses
$c=1.6$ of Section~\ref{sec:constants}).  Loader calls are per execution,
$4d+1$ with the degree $d$ for $c=2$.  $\kappa\bar p_F$ is the mean threshold over 200 Doppler replicates at
power SNR 7 (full periodic Haar transform, $c=2$).  The Doppler generator is
the one in Section~\ref{sec:dj}, with clean RMS $\sqrt{7}$, unit noise
standard deviation and noise seed $20261127$.}
\label{tab:resources}
\small
\begin{tabular}{rccrrrrc}
\toprule
$N$ & qubits ($+$ref) & $\kappa$ ($c=2$) & $\gamma$ ($c=2$) & $d$ ($c=2$) & $d$, global & loader calls ($c=2$) & $\kappa\bar p_F$\\
\midrule
8 & 11 (12) & 1.040 & $3.13\times10^{-3}$ & 3\,659 & 4\,399 & 14\,637 & 0.7014\\
16 & 13 (14) & 0.693 & $2.17\times10^{-3}$ & 5\,279 & 6\,599 & 21\,117 & 0.2959\\
32 & 15 (16) & 0.433 & $1.35\times10^{-3}$ & 8\,447 & 10\,559 & 33\,789 & 0.1134\\
64 & 17 (18) & 0.260 & $8.12\times10^{-4}$ & 14\,077 & 17\,597 & 56\,309 & 0.0418\\
128 & 19 (20) & 0.152 & $4.74\times10^{-4}$ & 24\,133 & 30\,165 & 96\,533 & 0.0156\\
256 & 21 (22) & 0.087 & $2.71\times10^{-4}$ & 42\,233 & 52\,791 & 168\,933 & 0.0079\\
512 & 23 (24) & 0.049 & $1.52\times10^{-4}$ & 75\,079 & 93\,849 & 300\,317 & 0.0036\\
1024 & 25 (26) & 0.027 & $8.46\times10^{-5}$ & 135\,143 & 168\,929 & 540\,573 & 0.0018\\
\bottomrule
\end{tabular}
\end{table}

\paragraph{The price of self-scaling.}
\label{sec:price}
The degree grows like $N/\log N$ because the block encodes \emph{energies}
$|a_i|^2$, and the cutoff in energy units is of order $\log N/N$.  For comparison, consider a variant that gives up full coherence.  If the
noise level $\sigma$ and the data norm $\|y\|_2$ are supplied classically, the
threshold in amplitude units is the known constant $c_\ell=\sigma
t_\ell/\|y\|_2$, and hard thresholding becomes an even step function of the
single amplitude $a_i$.  That amplitude is block-encoded with one loader call
by the load-and-XOR construction of \citet{FullQBAMS2026}, and an even
polynomial approximating $\ind\{|x|>c_\ell\}$ is applied to it.  Hard
thresholding is then the special case of that construction in which the
polynomial is a step.

For the same relative band $\rho$ in energy units, the transition half-width
in amplitude units is about $\rho\sqrt{\theta}/4$ at a threshold $\theta$ in energy
units, against $\rho\theta/2$ for the self-scaled block.  At the design floor
$\theta=\kappa p_{\min}$ the ratio of the two margins is
$$
\frac{1}{2\sqrt{\kappa\,p_{\min}}}.
$$
For the global cutoff with $c=1.6$, this ratio is about $8.1$ at
$N=128$ and $19.2$ at $N=1024$.  With $p_{\min}$ fixed, it grows
as $\sqrt{N/\log N}$.  Since the degree bounds for the two polynomial
constructions scale inversely with their respective transition widths at fixed
tolerance, the ratio explains the smaller degree bound for the
amplitude-based construction with supplied $\sigma$ and $\|y\|_2$.

\begin{remark}[Is the gap necessary?]\label{rem:gap}
Deciding whether an event of probability $p$ exceeds a cutoff with relative
precision $\rho$ costs of order $1/(\rho\sqrt p)$ queries by amplitude
estimation \citep{Brassard2002}, and this order cannot be improved in general
\citep{NayakWu1999}.  With $p$ of order $\log N/N$ this suggests that
$O(\sqrt{N/\log N}/\rho)$ loader calls might suffice even without importing
$\sigma$ and $\|y\|_2$.  A candidate route is coherent amplitude estimation of
$|a_i|^2$, controlled on the index register, and of $p_F$, followed by a
reversible comparison and uncomputation.  The difficulty is that coherent
estimation leaves residual garbage in its workspace registers, entangled with
$i$, and uncomputing or controlling it costs further repetitions and qubits.
Whether the self-scaled rule can be realized at the amplitude-estimation rate
is open, and the heuristic above is not a proof.
\end{remark}

\section{Numerical experiments}
\label{sec:experiments}

The experiments connect the threshold block of Proposition~\ref{prop:block},
the successful Kraus operator of Proposition~\ref{prop:kraus}, and the signed
readout of Proposition~\ref{prop:readout}.  We first verify the loader-only
coherent circuit on a small input, then illustrate how the hard decision, the
polynomial mask, and the sampled reconstruction relate in an eight-point Haar
example.  At $N=1024$ we illustrate levelwise cutoffs on the four
Donoho--Johnstone signals and use the global-cutoff results as a paired
reference.  A comparison at $N=512$ isolates the effect of the
noise-scale estimate.  These paired tables use one noise draw per signal and check that the
compiled circuit reproduces the rule.  Section~\ref{sec:repeated} then compares
the two hard rules on average over many noise draws.  Every experiment uses $c=1.6$ with the natural
logarithm $\log$ and one finest-band noise scale shared by all levels: the
energy (MLE) estimate \eqref{eq:estimator}, which the circuit computes.
The tables also report the MAD estimate.  The MAD needs the additional coherent circuit of
Appendix~\ref{app:coherent-mad}.

\subsection{Hard targets, polynomial masks, and signed readout}
\label{sec:setup}

The levels are numbered as in Section~\ref{sec:constants}: $N=2^J$, level $\ell$
has $N_\ell=2^\ell$ coefficients, and $F$ is the finest level $\ell=J-1$.  The
finest level is thus $\ell=9$ for $N=1024$ and $\ell=8$ for $N=512$, and with eight scaling
coefficients the coarsest is $\ell_0=3$ in both cases.  The noise scale is $\widehat\sigma$ of \eqref{eq:estimator}, the
square root of the mean squared finest-band coefficient.  For comparison we
also use the Gaussian-calibrated finest-band MAD \citep{DJ1994},
$$
\widehat\sigma_{\rm MAD}=\frac{{\rm median}_{i\in F}|d_i|}{\Phi^{-1}(0.75)},
$$
and the true $\sigma$.  The two choices of multiplier $t_\ell$ in
Section~\ref{sec:constants} give
\begin{align*}
\lambda^{\rm G}&=\widehat\sigma\sqrt{c\log N},\\
\lambda^{\rm L}_\ell&=\widehat\sigma\sqrt{c\log N_\ell},\qquad c=1.6.
\end{align*}
The global cutoff is common to all bands.  The levelwise rule varies the
multiplier and shares the noise estimate across bands.

For each rule, the \emph{hard target} retains a detail coefficient when
$|d_i|>\lambda_{\ell(i)}$.  With normalized amplitudes $a_i=d_i/\|y\|_2$, the
\emph{smoothed target} applies $\widetilde m_i=(1+P_d(\beta_i))/2$ on detail
indices, where
$$
\beta_i=\frac{|a_i|^2-\alpha_i}{L_{\rm B}},\qquad
\alpha_i=\Bigl(\frac{\lambda_{\ell(i)}}{\|y\|_2}\Bigr)^2,\qquad
L_{\rm B}=\begin{cases}
\max\{1,\max_\ell\kappa_\ell\}, & \text{energy estimate},\\
\max\{1,\max_{i\notin C}\alpha_i\}, & \text{MAD or true }\sigma.
\end{cases}
$$
For the energy estimate $\alpha_i=\kappa_{\ell(i)}p_F$, so $\beta_i$ is the
block eigenvalue of Proposition~\ref{prop:block} with $\eta=0$.  The scaling
band $C$ has weight one for both rules, and so does a level with zero cutoff
(Section~\ref{sec:construction}).  The centered sign approximation follows Appendix~\ref{app:poly},
with $\rho=0.2$, design floor $p_{\min}=1/32$ and polynomial tolerance
$\delta=10^{-3}$.  For the compiled numerical masks we set the common
half-width to $\rho/(2L_{\rm B})$ times the smallest positive value of
$\min(\alpha_i,\kappa_{\ell(i)}p_{\min})$ across active details.  This agrees
with Definition~\ref{def:design} for the energy estimate when
$p_F\ge p_{\min}$ and narrows the band on draws below that floor so that the
numerical benchmarks isolate polynomial approximation error even when $p_F$
dips below $p_{\min}$.  The width of these compiled masks then depends on the data.  The coherent circuit uses the fixed pre-data
design width throughout, so the larger benchmarks are not an end-to-end test of the
fixed-design circuit.  In both Donoho--Johnstone studies we include one
additional odd Chebyshev mode beyond the tail criterion of
Appendix~\ref{app:poly}.

At the degrees used for the benchmarks, the weights $\widetilde m_i$ are
evaluated classically using the normalized state and the specified noise
scale.  A one-qubit dilation (embedding the diagonal contraction
$\widetilde K$ into a unitary matrix on one extra ancilla qubit, analogous to
block encoding) then applies these weights.  Qiskit~2.6.3 and Aer~0.17.2
execute the wavelet transform, the success dilation, the inverse transform,
and the reference interference.  Projecting the flag onto zero gives the same
successful block $\widetilde K$ as the corresponding QSVT mask; the
complementary branches are not used.  The exact Aer probabilities give the
smoothed reconstruction, and the joint count contrasts give its signed
estimate using all shots in the denominator.  Because these larger
benchmarks compile $\widetilde K$ as a dilation and do not execute QSVT phase sequences, the reported success rates and shot variances do not capture
phase-synthesis error or control overhead.  The reported RMSE is
$\{\sum_r(\widehat f_r-f_r)^2/N\}^{1/2}$ against the clean signal $f$, with
one noise realization per signal in each paired comparison.

\subsection{Small-scale verification and eight-point Haar example}
\label{sec:toy}

\paragraph{Loader-only coherent check.}  To verify that the threshold block
can also be formed from loader queries, we first test an eight-point Doppler
input with the full Haar transform, nominal RSNR~5, and simulation noise
standard deviation one.  This check computes the band-energy comparison
inside the circuit, with the global cutoff, the finest-band energy estimate
and $c=1.6$ with the natural logarithm.  A broad degree-five sign
approximation,
$$
P(x)=\frac{15x-10x^3+3x^5}{8},
$$
allows us to execute the threshold block, phase sequence, and linear
combination together.  We check the synthesized real response on a scalar
grid before running the circuit.  The selected signed output vector agrees
with an independent polynomial calculation with a maximum absolute discrepancy
of $2.79\times10^{-13}$ in data units, and the heralded success probability is
$0.125346$.  So the coherent circuit builds and applies the mask correctly for one input with a broad transition.  The signed readout and the high-degree masks
in the remaining experiments use the compiled success dilation.

\paragraph{Eight-point Haar benchmark.}  We next examine the rounded noisy
sequence $y=(4.35,4.82,4.33,2.70,\allowbreak-3.09,-3.55,\allowbreak-0.54,0.58)$ with clean
counterpart $f=(4,4,4,4,\allowbreak-4,-4,0,0)$.  The full Haar transform has three
detail levels $\ell=0,1,2$ and a protected scaling coefficient.  The energy
estimate is $\widehat\sigma=0.7369$, giving $\lambda^{\rm G}=1.3441$.  This
cutoff retains only the two large signal details of magnitudes $8.061$ and
$3.340$, yielding the hard reconstruction
$(4.05,4.05,4.05,4.05,\allowbreak-3.32,-3.32,\allowbreak0.02,0.02)$ with RMSE $0.3420$.  The MAD
estimate, $\widehat\sigma_{\rm MAD}=0.8334$, gives $\lambda^{\rm G}=1.5202$
and retains the same two details, so under the global rule both scale estimates
give the same hard reconstruction.

\begin{figure}[tbp]
\centering
\IfFileExists{Figs/QThresh10_toy.pdf}{%
  \includegraphics[width=\textwidth]{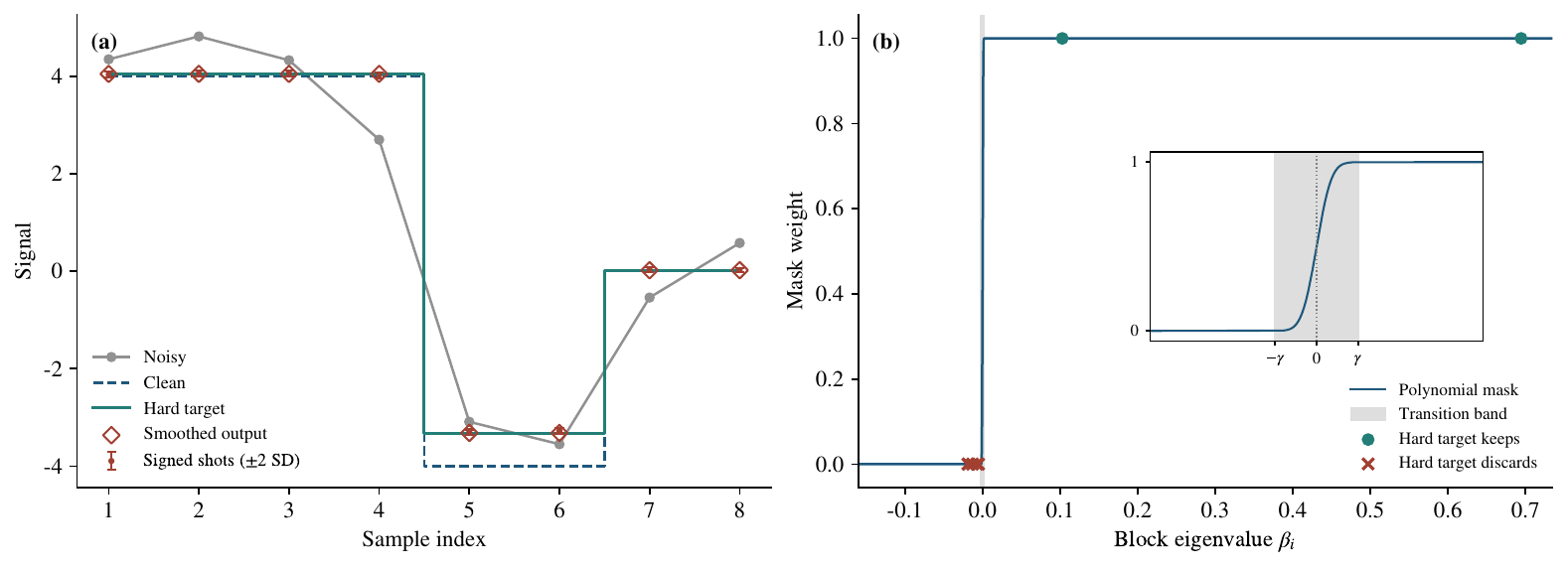}%
}{%
  \begin{tikzpicture}[x=1cm,y=1cm]
    \draw[black!40,fill=black!3] (0,0) rectangle (14.5,4.2);
    \node[font=\small\bfseries,align=center,text=black!75] at (7.25,2.35)
      {External figure omitted in standalone build: \texttt{Figs/QThresh10\_toy.pdf}};
    \node[font=\footnotesize,align=center,text=black!65] at (7.25,1.65)
      {Global Haar ($N=8$, $d=5\,759$, $\gamma\approx0.00199$) and $10^5$-shot signed readout.};
  \end{tikzpicture}%
}
\caption{Global-cutoff Haar example at $N=8$ ($c=1.6$, natural logarithm),
separate from the degree-five loader-only check.  Panel~(a) compares the
exact hard target, the smoothed Aer output, and the signed estimate from
$10^5$ shots.  Bars are two theoretical shot standard deviations from
Proposition~\ref{prop:readout}.  Panel~(b) shows the centered polynomial mask
of degree $5\,759$ and the seven detail coefficients at their block
eigenvalues.  The inset resolves the shaded transition $[-\gamma,\gamma]$,
with $\gamma\approx0.00199$.}
\label{fig:toy}
\end{figure}
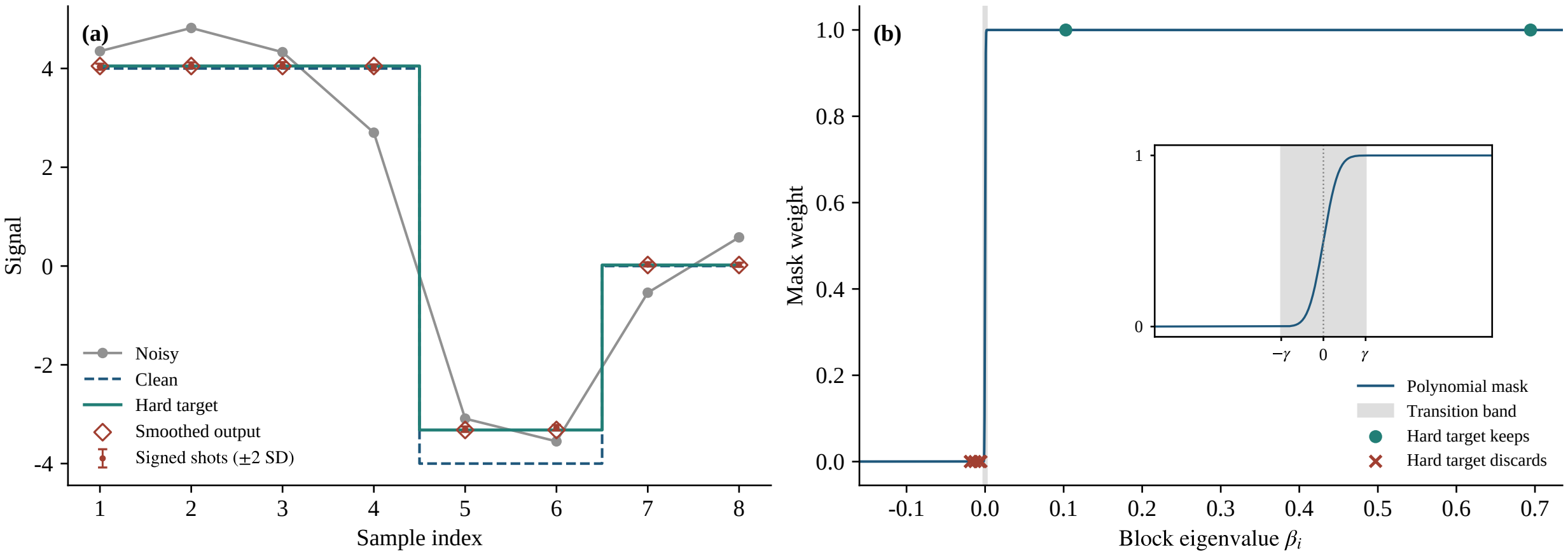

\begin{table}[tbp]
\centering\small
\caption{Eight-point Haar results with the energy estimate \eqref{eq:estimator}
and $c=1.6$ (natural logarithm).  The noisy input has RMSE $0.7291$.
Signed-shot RMSE uses $10^5$ shots per rule.  The coarsest levelwise
cutoff is $0.0000$ under the benchmark's zero-cutoff convention for
$\ell=0$.}
\label{tab:toy-current}
\begin{tabular}{@{}llrrrr@{}}
\toprule
Rule & Cutoff(s) in coarse-to-fine order & Hard & Smoothed Aer & Signed shots & $d$\\
\midrule
Global & $1.3441$ & 0.3420 & 0.3423 & 0.3577 & 5\,759\\
Levelwise & $0.0000,\ 0.7760,\ 1.0974$ & 0.6528 & 0.6528 & 0.6635 & 17\,275\\
\bottomrule
\end{tabular}
\end{table}

Panel~(b) of Figure~\ref{fig:toy} shows the role of the sign of
$\beta_i$.  The two details above the global cutoff, at $\beta_i=0.103$ and
$0.694$, receive weights close to one, while the five details below it, at
$\beta_i$ between $-0.019$ and $-0.005$, receive weights close to zero.  No
coefficient falls in the transition band, so Proposition~\ref{prop:error}
bounds the difference between the smoothed and hard reconstructions by
$\delta/2$ in amplitude units.  Their original signed amplitudes pass into
the inverse wavelet transform multiplied by these weights.  In the levelwise
comparison in Table~\ref{tab:toy-current}, the lower cutoffs at $\ell=1$ and
$\ell=2$ also admit two pure-noise details ($1.070$ and $1.153$).  This
raises the MLE hard RMSE from $0.3420$ to $0.6528$ even though the success
probability increases from $0.9633$ to $0.9907$, whereas under the larger
MAD scale ($\lambda^{\rm L}_2=1.2413$) the finest-band noise detail is
rejected and the levelwise hard RMSE is $0.5100$.  The retained energy and the error relative to the clean signal therefore
measure different things.

\subsection{Levelwise thresholding of Donoho--Johnstone signals at \texorpdfstring{$N=1024$}{N=1024}}
\label{sec:dj}

We sample the four Donoho--Johnstone functions \citep{DJ1994} at
$t_r=(r+\frac12)/N$, $r=0,\ldots,N-1$.  For each sampled vector $f_0$, we
first rescale the clean signal and then add independent Gaussian noise:
\begin{align*}
f&=\frac{5\sqrt N}{\|f_0\|_2}\,f_0,\\
y_r&=f_r+\varepsilon_r,\qquad \varepsilon_r\stackrel{\rm iid}{\sim}N(0,1).
\end{align*}
Thus the generation noise level is $\sigma=1$ and the clean signal RMS is 5,
giving ${\rm RSNR}=\|f\|_2/(\sqrt N\sigma)=5$ and power SNR 25.  The value
$\sigma=1$ is used for data generation and for the true-$\sigma$ benchmark
only.

The periodic transforms use Haar for Blocks, six-tap Daubechies-3 for Bumps,
and eight-tap Symmlet-4 for Doppler and HeaviSine.  Seven detail levels
$\ell=3,\ldots,9$ are thresholded and eight scaling coefficients are protected.
Within each signal the two threshold rules and the three scale estimates
receive the same noisy vector.  The noise stream uses seed $20261127+k$ for
the signals in Table~\ref{tab:dj-current}, starting at $k=0$.

\begin{table}[t]
\centering\small
\setlength{\tabcolsep}{4pt}
\caption{Paired length-1024 results, RSNR~5, one realization per signal,
$c=1.6$ (natural logarithm).  Top: the finest-band energy (MLE) estimate
\eqref{eq:estimator} and the MAD estimate, with the global cutoff and the
coarsest and finest levelwise cutoffs under the MLE (MAD cutoffs scale by
$\widehat\sigma_{\rm MAD}/\widehat\sigma_{\rm MLE}$).  Bottom: RMSE against
the clean signal $f$ for the exact hard rule and the exact Aer probabilities
of the smoothed dilation, using the energy (MLE) and MAD scales computed in
the benchmark code.  The true-$\sigma$ column gives the hard target.
``Shots'' uses $10^6$ signed readout shots with the MLE (all-shot
denominator).}
\label{tab:dj-current}
\begin{tabular}{@{}lrrrrr@{}}
\toprule
Signal & $\widehat\sigma_{\rm MLE}$ & $\widehat\sigma_{\rm MAD}$ & $\lambda^{\rm G}$ & $\lambda^{\rm L}_3$ & $\lambda^{\rm L}_9$\\
\midrule
Doppler & 1.0299 & 1.0285 & 3.430 & 1.879 & 3.254\\
Blocks & 1.1558 & 1.1112 & 3.849 & 2.108 & 3.652\\
Bumps & 1.2578 & 1.0615 & 4.189 & 2.294 & 3.974\\
HeaviSine & 0.9562 & 0.9484 & 3.184 & 1.744 & 3.021\\
\bottomrule
\end{tabular}\par\medskip
\begin{tabular}{@{}ll r rrr rr r@{}}
\toprule
& & & \multicolumn{3}{c}{MLE} & \multicolumn{2}{c}{MAD} & True $\sigma$\\
\cmidrule(lr){4-6}\cmidrule(lr){7-8}\cmidrule(l){9-9}
Rule & Signal & Noisy & Hard & Aer & Shots & Hard & Aer & Hard\\
\midrule
Global & Doppler & 0.9826 & 0.4823 & 0.4821 & 0.5078 & 0.4823 & 0.4821 & 0.4823\\
 & Blocks & 0.9930 & 0.3600 & 0.3600 & 0.3868 & 0.3600 & 0.3475 & 0.3251\\
 & Bumps & 1.0138 & 0.7183 & 0.7191 & 0.7382 & 0.6781 & 0.6726 & 0.6461\\
 & HeaviSine & 0.9871 & 0.2464 & 0.2462 & 0.2990 & 0.2464 & 0.2477 & 0.2240\\
\midrule
Levelwise & Doppler & 0.9826 & 0.4159 & 0.4159 & 0.4432 & 0.4159 & 0.4159 & 0.3999\\
 & Blocks & 0.9930 & 0.3055 & 0.3069 & 0.3434 & 0.3055 & 0.3055 & 0.3194\\
 & Bumps & 1.0138 & 0.6433 & 0.6433 & 0.6774 & 0.6198 & 0.6197 & 0.6153\\
 & HeaviSine & 0.9871 & 0.3131 & 0.3130 & 0.3526 & 0.3131 & 0.3157 & 0.2891\\
\bottomrule
\end{tabular}
\end{table}

\begin{figure}[tbp]
\centering
\IfFileExists{Figs/QThresh10_DJ_levelwise.pdf}{%
  \includegraphics[width=\textwidth]{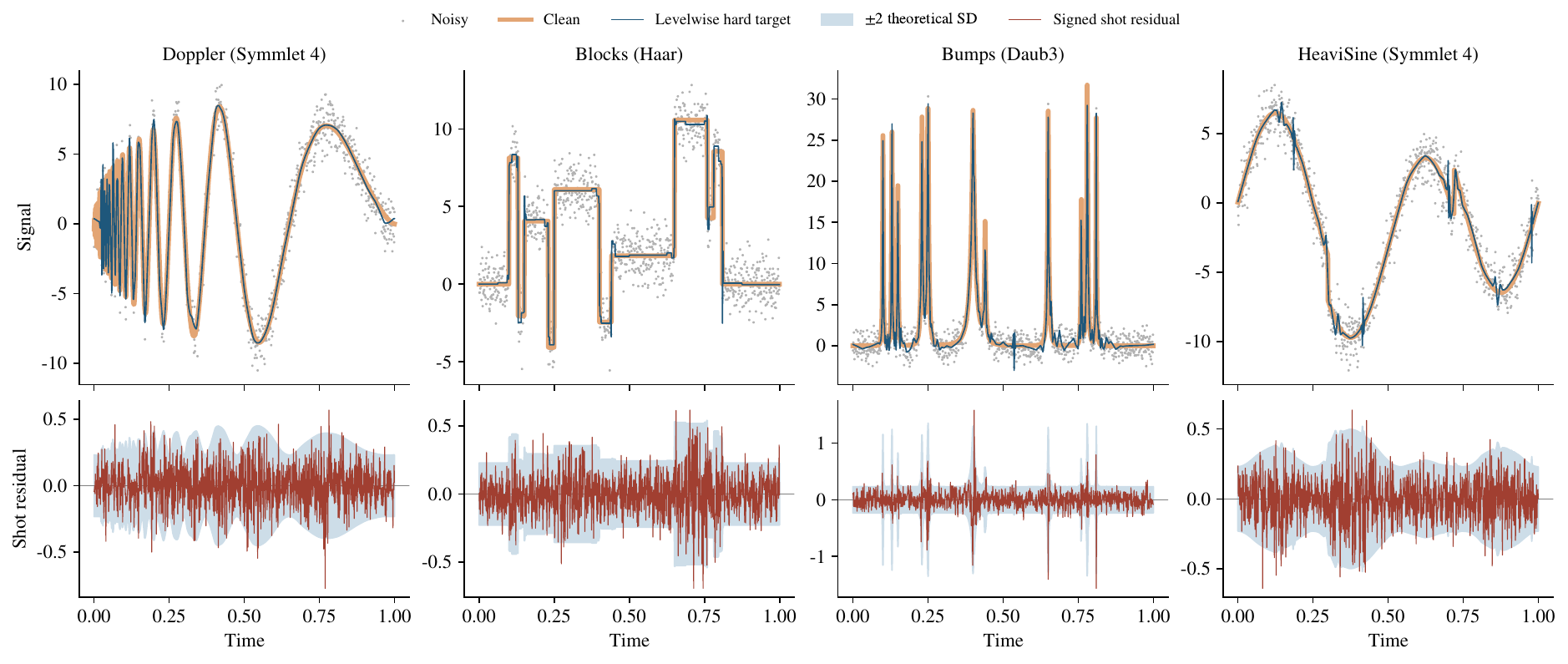}%
}{%
  \begin{tikzpicture}[x=1cm,y=1cm]
    \draw[black!40,fill=black!3] (0,0) rectangle (14.5,4.4);
    \node[font=\small\bfseries,align=center,text=black!75] at (7.25,2.45)
      {External figure omitted in standalone build: \texttt{Figs/QThresh10\_DJ\_levelwise.pdf}};
    \node[font=\footnotesize,align=center,text=black!65] at (7.25,1.75)
      {Donoho--Johnstone levelwise thresholding ($N=1024$, RSNR~5) and $10^6$-shot residuals.};
  \end{tikzpicture}%
}
\caption{Levelwise thresholding of the Donoho--Johnstone signals at
$N=1024$, RSNR~5, with unit noise standard deviation and the energy estimate
of $\sigma$ ($c=1.6$, natural logarithm).  Upper panels: noisy data (grey
points), the clean signal (broad orange band) and the levelwise hard target
(thin blue line), so the estimate departs from the clean signal where the
line leaves the band.  Lower panels: the signed estimate from $10^6$ shots
minus the smoothed Aer reconstruction, with the $\pm2$ standard-deviation
band of Proposition~\ref{prop:readout}.}
\label{fig:signals}
\end{figure}
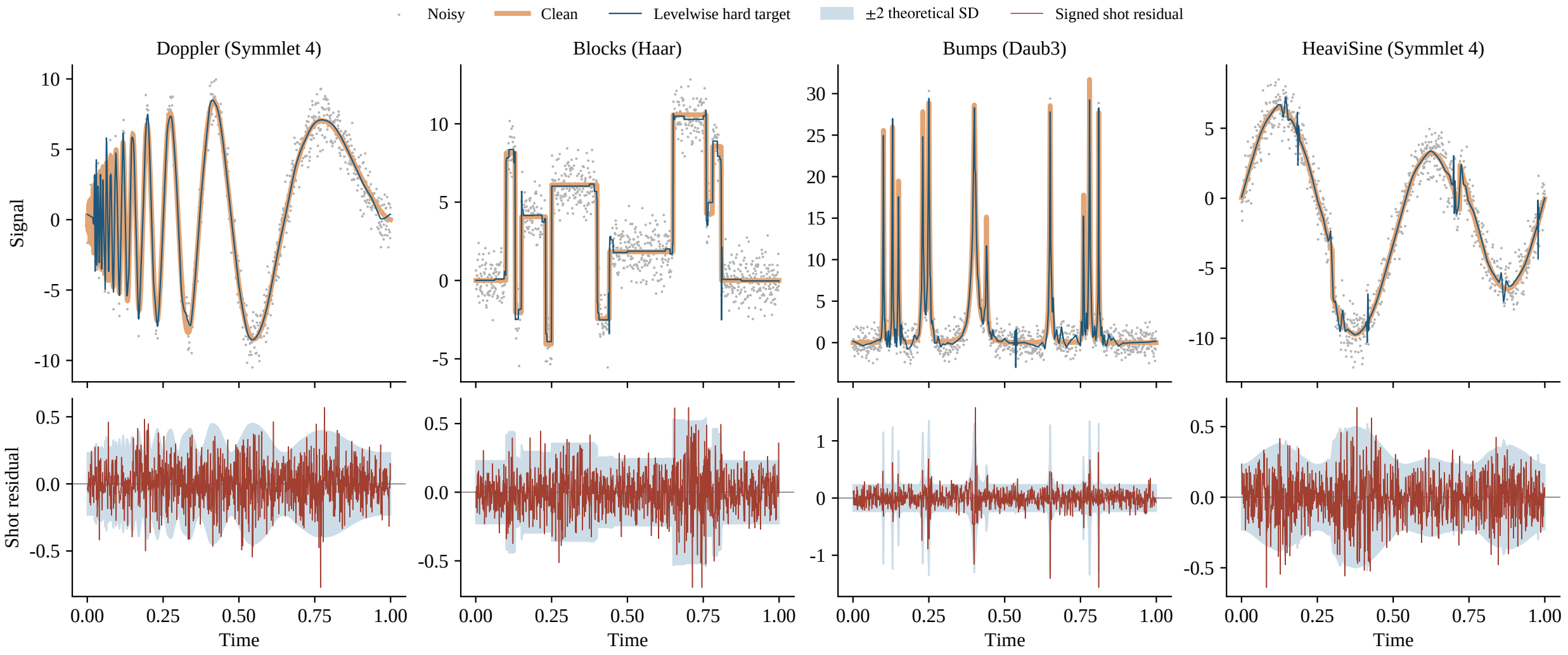

Relative to the global rule, the levelwise rule lowers the cutoffs,
especially at the coarser detail levels (Table~\ref{tab:dj-current}).  With
the energy estimate, the levelwise hard target reduces RMSE for Doppler,
Blocks and Bumps.  For HeaviSine the global rule gives the smaller RMSE.
These rankings are for one noise
draw per signal.  The HeaviSine draw is an unusual one, and on average the two
rules are nearly equal for that signal (Section~\ref{sec:repeated}).  The shot residuals in the lower
panels of Figure~\ref{fig:signals} follow the variance envelope predicted by
Proposition~\ref{prop:readout}, which is widest where the signal amplitude is
large.  The close agreement between the hard and smoothed reconstructions
reflects the narrow transition band.  Any small discrepancy comes from the few
coefficients in the transition band, which the smoothed mask attenuates
instead of keeping or killing (Proposition~\ref{prop:error}).

The energy estimate $\widehat\sigma_{\rm MLE}$ is within $1\%$ of the MAD
for Doppler and HeaviSine.  For Blocks and Bumps the finest band carries
jumps and peaks, so the energy estimate exceeds the MAD by $4\%$ and $18\%$.
With $c=1.6$ and the natural logarithm, the polynomial degrees under the MLE
range from $171\,949$ to $297\,617$ for the global rule and from $573\,157$ to
$992\,049$ for the levelwise rule; their ratio is approximately
$(\lambda^{\rm G}/\lambda^{\rm L}_3)^2=10/3$.  The smallest levelwise cutoff
restricts the common transition width, which is the degree cost discussed in
Section~\ref{sec:resources}.  These degrees are
larger than the reference value $168\,929$ of Table~\ref{tab:resources}, and the reason is the value of $p_F$, which lies between $0.018$ and $0.031$ for the four signals,
below the floor $p_{\min}=1/32$.  The compiled masks narrow the transition band
accordingly, and the degree grows by the factor $p_{\min}/p_F$, from $1.02$ for
Bumps to $1.76$ for HeaviSine.  The normalization is $L_{\rm B}=1$ in all these runs, and the extra Chebyshev
mode adds only two to the degree.  We also evaluated the masks of the fixed
design numerically.  Their degrees do not depend on the signal, $168\,931$ for the global
rule and $563\,099$ for the levelwise rule with the extra mode, and their
smoothed RMSE differs from that of the compiled masks by about $0.002$ or less.  At $N=512$
the largest such difference is $0.015$, for HeaviSine with the global rule.  The Aer runs implement the resulting success dilations and do not execute phase sequences
at these degrees.

\subsection{Effect of the noise-scale estimate}
\label{sec:shared}

A smaller cutoff at coarser levels is useful only when the noise-scale estimate does not absorb the signal.  Table~\ref{tab:n512} examines
this in a separate paired $N=512$ study.  It uses six detail
levels $\ell=3,\ldots,8$, eight protected scaling coefficients, $c=1.6$ with the natural
logarithm, nominal RSNR~5 and $\sigma=1$, with the signals, wavelets and
seeds of Section~\ref{sec:dj}.  It keeps the multipliers fixed and varies only
the finest-band scale: the energy estimate, the MAD, and the true $\sigma$.

\begin{table}[t]
\centering\small
\setlength{\tabcolsep}{4pt}
\caption{Paired length-512 results, RSNR~5, one realization per signal,
$c=1.6$ (natural logarithm).  Top: the finest-band energy (MLE) estimate
\eqref{eq:estimator} and the MAD estimate, with the global cutoff and the
coarsest and finest levelwise cutoffs under the MLE (MAD cutoffs scale by
$\widehat\sigma_{\rm MAD}/\widehat\sigma_{\rm MLE}$).  Bottom: RMSE against
the clean signal $f$ for the exact hard rule and the exact Aer probabilities
of the smoothed dilation, using the energy (MLE) and MAD scales computed in
the benchmark code.  The true-$\sigma$ column gives the hard target.}
\label{tab:n512}
\begin{tabular}{@{}lrrrrr@{}}
\toprule
Signal & $\widehat\sigma_{\rm MLE}$ & $\widehat\sigma_{\rm MAD}$ & $\lambda^{\rm G}$ & $\lambda^{\rm L}_3$ & $\lambda^{\rm L}_8$\\
\midrule
Doppler & 1.0964 & 0.9887 & 3.464 & 2.000 & 3.266\\
Blocks & 1.4242 & 1.0514 & 4.499 & 2.598 & 4.242\\
Bumps & 2.0290 & 1.0736 & 6.410 & 3.701 & 6.044\\
HeaviSine & 0.9536 & 0.9664 & 3.013 & 1.739 & 2.841\\
\bottomrule
\end{tabular}\par\medskip
\begin{tabular}{@{}ll r rr rr r@{}}
\toprule
& & & \multicolumn{2}{c}{MLE} & \multicolumn{2}{c}{MAD} & True $\sigma$\\
\cmidrule(lr){4-5}\cmidrule(lr){6-7}\cmidrule(l){8-8}
Rule & Signal & Noisy & Hard & Aer & Hard & Aer & Hard\\
\midrule
Global & Doppler & 0.9815 & 0.5826 & 0.5779 & 0.5523 & 0.5456 & 0.5523\\
 & Blocks & 0.9722 & 0.6048 & 0.6047 & 0.4791 & 0.4742 & 0.4435\\
 & Bumps & 1.0223 & 1.2258 & 1.2256 & 0.6753 & 0.6766 & 0.6624\\
 & HeaviSine & 0.9822 & 0.3609 & 0.3559 & 0.3609 & 0.3433 & 0.3111\\
\midrule
Levelwise & Doppler & 0.9815 & 0.5302 & 0.5299 & 0.5041 & 0.4970 & 0.4878\\
 & Blocks & 0.9722 & 0.4964 & 0.4999 & 0.4061 & 0.4061 & 0.3842\\
 & Bumps & 1.0223 & 1.0953 & 1.0951 & 0.6472 & 0.6465 & 0.6598\\
 & HeaviSine & 0.9822 & 0.3630 & 0.3630 & 0.3630 & 0.3545 & 0.3530\\
\bottomrule
\end{tabular}
\end{table}

With half as many samples the finest band carries more of the signal, and the
energy estimate is inflated by $10\%$ for Doppler, $42\%$ for Blocks and
$103\%$ for Bumps; for HeaviSine it falls $5\%$ below $\sigma$.  The MAD stays
within $8\%$ of $\sigma$ for all four signals, keeping the thresholds close to
the true-$\sigma$ benchmark.  Under the energy estimate, signal leaking into the finest band inflates the
cutoffs and reduces accuracy.  The effect is largest for Bumps, where
$\lambda^{\rm G}$ rises to $6.410$.  The levelwise cutoffs lower the thresholds
at coarse scales, where the signal energy is concentrated.

The coherent energy estimate is good enough when the finest band is
noise-dominated, as for Doppler and HeaviSine at $N=1024$, and the error
can rise considerably when the finest band carries fine-scale structure.  For Bumps at
$N=512$, switching from the energy scale to the MAD reduces global hard RMSE
from $1.2258$ to $0.6753$ and levelwise hard RMSE from $1.0953$ to $0.6472$.
A coherent MAD would require the additional circuit of
Appendix~\ref{app:coherent-mad}.

\subsection{Average performance over repeated noise}
\label{sec:repeated}

Tables~\ref{tab:dj-current} and~\ref{tab:n512} show that the compiled circuit reproduces the hard rule, and one draw per signal is enough for that. To say which of the two rules is better we need many draws. Here we repeat the noise and keep everything else as in
Sections~\ref{sec:dj} and~\ref{sec:shared}.  Only the exact hard rule is needed,
so no circuit is run.  For each signal and each $N$ we use $50\,000$ independent
draws, and both rules and all three noise scales see the same draws.
Since $W$ is orthogonal, the noise is generated directly in the wavelet domain.

\begin{table}[t]
\centering\small
\setlength{\tabcolsep}{4pt}
\caption{Mean RMSE of the exact hard rules over $50\,000$ noise draws, RSNR~5,
$c=1.6$ (natural logarithm).  The columns ``Lev.'' are for the levelwise rule and
``\%'' is the percentage of draws in which it has the smaller RMSE.  The Monte
Carlo standard errors of the means are below $0.0003$.}
\label{tab:repeated}
\begin{tabular}{@{}rl rrr rrr rrr@{}}
\toprule
& & \multicolumn{3}{c}{MLE} & \multicolumn{3}{c}{MAD} & \multicolumn{3}{c}{True $\sigma$}\\
\cmidrule(lr){3-5}\cmidrule(lr){6-8}\cmidrule(l){9-11}
$N$ & Signal & Global & Lev. & \% & Global & Lev. & \% & Global & Lev. & \%\\
\midrule
1024 & Doppler & 0.4578 & 0.4281 & 85.4 & 0.4584 & 0.4306 & 81.8 & 0.4542 & 0.4303 & 80.6\\
 & Blocks & 0.3618 & 0.3353 & 78.8 & 0.3508 & 0.3479 & 52.0 & 0.3479 & 0.3474 & 49.6\\
 & Bumps & 0.6955 & 0.6215 & 100.0 & 0.6204 & 0.5721 & 98.2 & 0.6073 & 0.5656 & 97.3\\
 & HeaviSine & 0.2982 & 0.2962 & 51.8 & 0.3004 & 0.2990 & 50.7 & 0.2983 & 0.2973 & 50.8\\
\midrule
512 & Doppler & 0.5978 & 0.5544 & 89.5 & 0.5827 & 0.5525 & 79.1 & 0.5695 & 0.5489 & 72.8\\
 & Blocks & 0.6578 & 0.5641 & 98.9 & 0.5114 & 0.4835 & 73.2 & 0.4969 & 0.4798 & 66.1\\
 & Bumps & 1.2862 & 1.0863 & 100.0 & 0.7662 & 0.7059 & 96.8 & 0.7251 & 0.6854 & 91.8\\
 & HeaviSine & 0.3875 & 0.3703 & 63.6 & 0.3921 & 0.3752 & 61.4 & 0.3871 & 0.3725 & 62.3\\
\bottomrule
\end{tabular}
\end{table}

Table~\ref{tab:repeated} gives the results.  At $N=1024$ with the energy
estimate, the levelwise rule lowers the mean RMSE by $0.030$ for Doppler,
$0.027$ for Blocks and $0.074$ for Bumps.  For HeaviSine the
difference is $0.002$, which is of no practical importance, and each rule wins in about half
of the draws.  The draw in Table~\ref{tab:dj-current}, where the global rule is
better by $0.067$, is far from typical: only 2.1\% of the draws
favor the global rule by that much.  At $N=512$ the levelwise rule is better on
average for all four signals, including HeaviSine.

The gain for Blocks at $N=1024$ depends on the noise scale.  It is $0.027$ with
the energy estimate, $0.003$ with the MAD, and below $0.001$ with the true
$\sigma$.  This comes from the size of the cutoffs. For this signal the
levelwise cutoffs with $c=1.6$ are somewhat too low, and the jumps in the finest
band raise $\widehat\sigma_{\rm MLE}$ above $\sigma$ by 10\% on
average.  To see the effect of this alone, we took the true $\sigma$ and multiplied
all cutoffs by $1.1$.  The mean RMSE of the levelwise rule went down from
$0.3474$ to $0.3348$, and that of the global rule went up from
$0.3479$ to $0.3619$.  So a moderate inflation helps one rule and hurts the
other.  The energy is still a worse estimate of $\sigma$, but for this signal and this $c$ it gives a better cutoff.

When the inflation is large it hurts both rules.  At $N=512$ the energy estimate
exceeds $\sigma$ on average by 41\% for Blocks and 99\% for Bumps.  Replacing it by
the MAD lowers the mean RMSE for Bumps from $1.286$ to $0.766$ for the
global rule and from $1.086$ to $0.706$ for the levelwise rule, in agreement with
the single draws of Table~\ref{tab:n512}.

These comparisons are for $c=1.6$ and RSNR~5.  The near tie for HeaviSine, for
example, depends on $c$.  With the true $\sigma$ and all cutoffs multiplied by $1.2$, which
corresponds to $c\approx2.3$, the mean RMSE at $N=1024$ is $0.2646$ for the
levelwise rule and $0.3183$ for the global rule.

\section{Discussion}
\label{sec:discussion}

\paragraph{What is and is not quantum.}  Once the data are available as a
reusable loading unitary, a single coherent circuit forms the wavelet
amplitudes, encodes the finest-band energy, builds the threshold operator,
generates the mask as a Kraus operator, and synthesizes the denoised state.
The threshold does not appear as a number.  It is the spectral shift
$-\kappa_{\ell(i)}p_F$ of $B$.  Proposition~\ref{prop:nogo} shows that a fixed
single-copy instrument cannot do this, and Proposition~\ref{prop:unique}
shows why hard thresholding is the rule for which a single comparison
suffices.  For classical input data the loader dominates the cost and the
output must be sampled, so the method realizes the rule at the encoding level and gives no speedup.

\paragraph{Choosing the threshold.}  The global and levelwise rules of
Section~\ref{sec:constants} have the same circuit and differ only in rotation angles.  Their cost differs through the smallest
constant.  For an orthonormal
transform of independent Gaussian noise with known scale, the universal cutoff
($c=2$) removes all noise details with probability tending to one.  Using
$c=1.6$ with the natural logarithm ($\sqrt{1.6\log N}$) places the multiplier
moderately below the universal constant $\sqrt{2\log N}$, reducing
oversmoothing bias on finite signals while increasing the polynomial degree by
roughly $25\%$ relative to $c=2$.  In the eight-point example the global
cutoff rejects two noise-only details that the levelwise cutoffs admit, whereas
at length 1024 the levelwise hard rule has lower mean RMSE for three of the
four signals and about the same for the fourth (Table~\ref{tab:repeated}), while increasing the polynomial degree by a factor of about
$(\lambda^{\rm G}/\min_\ell\lambda^{\rm L}_\ell)^2=10/3$.  We recommend reporting the cutoff and the approximation cost together.

\paragraph{The price of self-coherence.}
For the global cutoff, the energy-based block has a narrower transition band
than the amplitude-based block with supplied $\sigma$ and $\|y\|_2$.  This
difference accounts for the $\sqrt{N/\log N}$ factor in the comparison of
their degree bounds (Section~\ref{sec:price}).  Whether a different
self-scaled construction can match the supplied-scale query cost remains open
(Remark~\ref{rem:gap}).

\paragraph{Robust noise estimation.}  The circuit estimates $\sigma$ by
maximum likelihood from the finest-band energy, which signal in that band
inflates.  A moderate inflation is not always harmful, as Blocks at $N=1024$ shows
(Section~\ref{sec:repeated}).  At $N=1024$, the two scale estimates are close for Doppler and
HeaviSine.  For Bumps at $N=512$, the estimated scale changes the threshold enough to affect the reconstruction substantially.  The finest-band MAD recovers
most of this loss.  It is compatible with the signal-in, signal-out requirement, but it needs an additional coherent circuit, a quantum approximate median over
the finest band (Appendix~\ref{app:coherent-mad}).  A trimmed energy,
computed after a first coherent thresholding pass within $F$, is a simpler
alternative.  Both add loader calls and need a separate analysis, and we leave
them to future work.

\paragraph{Toward hardware.}  The degree-five test demonstrates the coherent
block and mask on a small state.  The compiled-mask experiments assess the
threshold rules and signed readout at larger sizes.  Executing the
high-degree loader-only circuit on a quantum backend would require stable phase
synthesis \citep{Dong2021} and a transpiled resource analysis at those
degrees.  A coherent MAD computation would introduce additional loader
queries.

\section{Conclusion}

A fully coherent approximation to hard thresholding with a data-estimated threshold can be
constructed for amplitude-encoded wavelet coefficients, with an error controlled by the design.  The noisy signal enters
as a loading unitary and the denoised signal leaves as a heralded state, with
no classical feedback.  A Hermitian threshold block with one loading call and
one inverse places the threshold in its spectrum, for both global and levelwise constants.  A data-independent sign polynomial turns the block into a
Kraus mask, and an interference readout returns signed values with known
variance.  Under the endpoint conditions of Proposition~\ref{prop:unique}, hard thresholding is the one ratio-type rule that a single
comparison can realize, and no fixed single-copy instrument can realize it.
The global rule uses $2\log_2N+5$ logical qubits.  Levelwise constants add a level register of
order $\log\log N$ qubits, and signed readout adds one qubit.  The cost lies in the polynomial degree,
which is $O(N/\log N)$ for the global cutoff and $O(N)$ for levelwise
cutoffs with a fixed smallest band size, at fixed design parameters.
Statistically, the circuit inherits the behavior of the rule it implements.
With the coherent energy estimate of the noise level it performs much like the robust
MAD when the finest band is noise-dominated and degrades when that band carries strong signal.
Averaged over the noise, levelwise constants improve on the global one for Doppler, Blocks and
Bumps and are about equal to it for HeaviSine at $N=1024$.  A robust scale estimate that can be
computed coherently is the part that most needs further work.

\section*{Acknowledgment}
The author thanks Spilios Dimakopoulos, who independently reproduced the
hard-rule values of Table~\ref{tab:dj-current}, noticed that the HeaviSine draw is unusual and
suggested the comparison over repeated noise in Section~\ref{sec:repeated}.

\section*{Data and code availability}
The synthesis, numerical checks, signal generation, compiled Aer
experiments, and figures for Section~\ref{sec:experiments} are provided in
the accompanying notebook and script bundle.  Appendix~\ref{app:repro}
identifies the notebook or script for each experiment and records the random
seeds.

\section*{Appendix}
\phantomsection\addcontentsline{toc}{section}{Appendix}
\appendix

\section{Relation to prior quantum wavelet and amplitude-transformation work}
\label{app:literature}

Quantum wavelet transforms have been studied since the late 1990s
\citep{Hoyer1997,FijanyWilliams1998,Klappenecker1999,LiEtAl2018,BagherimehrabAspuruGuzik2024,Nakahira2021,Vidakovic2025QNDWT}. Existing
methods carry out the nonlinear shrinkage step in different ways, and they
differ in data representation, required classical side information, and output
type.  Table~\ref{tab:literature} compares six approaches by encoding model, classical inputs required
during denoising, output form, and supported shrinkage rules.

\begin{table}[h]
\centering\small
\setlength{\tabcolsep}{4pt}\renewcommand{\arraystretch}{1.15}
\caption{Comparison of quantum wavelet denoising and nonlinear amplitude-filtering approaches.}
\label{tab:literature}
\begin{tabular}{@{}>{\raggedright\arraybackslash}p{3.0cm}llll@{}}
\toprule
Approach & Encoding & Classical input & Output & Supported rules\\
\midrule
Hybrid QWT + sampling & Amplitude & Noise scale, norm & Classical vector & Any\\
External Kraus mask\newline\citep{Vidakovic2025} & Amplitude & Attenuation vector $(s_i)$ & Quantum state & Any (precomputed)\\
Basis-encoded comparators & Basis (bitstring) & Threshold $\lambda$ & Quantum register & Hard / piecewise\\
Matrix SVT\newline\citep{Duan2017,Duan2018} & Matrix / operator & Cutoff $\tau$ & Quantum state & Singular-value filter\\
Fixed-scale QSVT\newline\citep{Guo2024} & Amplitude & Scale $\sigma$, norm $\|y\|_2$ & Quantum state & Smooth \& hard\\
Coherent BAMS\newline\citep{FullQBAMS2026} & Amplitude & $\sigma$, $\|y\|_2$, prior params & Quantum state & Bayesian shrinkage\\
\addlinespace
\textbf{This work} & \textbf{Amplitude} & \textbf{Constants $(t_\ell)$ only} & \textbf{Heralded state} & \textbf{Self-scaled hard}\\
\bottomrule
\end{tabular}
\end{table}

\paragraph{Basis-encoded vs.\ amplitude-encoded quantum denoising.}
Related approaches include frequency-domain quantum image filtering
\citep{CaraimanManta2013} and quantum wavelet image denoising with a
thresholding oracle \citep{Chakraborty2020}.  In the novel enhanced quantum representation (NEQR), an example of basis encoding, one stores each pixel's
gray level as a binary string in a value register correlated with its
address \citep{ZhangEtAl2013}.  When wavelet coefficients are available in
a signed fixed-point value register, a reversible comparator can mark
the addresses whose coefficients satisfy $|d_i|>\lambda$ for a supplied
threshold $\lambda$.  The cost of preparing that address--value state
depends on the loading model.

In the amplitude encoding used here, the normalized wavelet coefficients
are amplitudes of a state of $J=\log_2 N$ qubits.  The circuit encodes the
threshold comparison in the diagonal of a block-encoded operator
(Proposition~\ref{prop:block}).  Proposition~\ref{prop:nogo} shows that, under its stated conditions, a fixed instrument acting on one copy
cannot implement the data-adaptive hard-thresholding rule.

\paragraph{Matrix singular value thresholding vs.\ wavelet coefficient thresholding.}
In quantum machine learning and low-rank matrix recovery, quantum singular
value thresholding (SVT) algorithms \citep{Duan2017,Duan2018} and QSVT
spectral filters \citep{GSLW2019} apply a threshold or soft-shrinkage filter
to the \emph{singular values of a matrix} against a pre-specified cutoff
$\tau$.  Although the acronym QSVT is shared, the mathematical object differs.  Matrix SVT filters the spectrum of an input operator using a fixed
external threshold, whereas the present construction filters the
\emph{amplitudes of a wavelet state vector} against a threshold
$\widehat\sigma t_\ell$ estimated internally from the finest detail band of
the same state.

\paragraph{Fixed-scale vs.\ self-scaled nonlinear amplitude transformations.}
Several QSVT and qubitization algorithms apply nonlinear functions
$a_i\mapsto\phi(a_i)$ directly to state amplitudes, including nonlinear
amplitude transformations \citep{Guo2024,RattewRebentrost2023} and
state-preparation schemes without coherent arithmetic
\citep{HolmesMatsuura2020,McArdle2022}.  In all such methods the
nonlinearity $\phi$ is fixed before the state is seen, which in a denoising
context corresponds to importing both the noise level $\sigma$ and the data
norm $\|y\|_2$ so that $c_\ell=\sigma t_\ell/\|y\|_2$ is a known constant
(as in \citet{FullQBAMS2026} and Section~\ref{sec:price}).  When $\sigma$
and $\|y\|_2$ are withheld, the decision for coordinate $i$ depends on the
ratio $|a_i|^2/(\kappa_\ell p_F)$ of two data-dependent functionals of the
state.  Proposition~\ref{prop:unique} shows that, under its endpoint conditions, hard thresholding is
the unique ratio-type rule that factors through a single affine comparison
$|a_i|^2-\kappa_\ell p_F$ inside one block encoding.

\paragraph{Extensions to structured classical shrinkage rules.}
Within the classical wavelet literature, refinements of coordinatewise hard
thresholding include level-dependent thresholds \citep{DJ1994}, empirical
SURE thresholds \citep{DonohoJohnstone1995}, Bayesian spike-and-slab rules
\citep{ASS1998,Vidakovic1998}, and block thresholding
\citep{Cai1999,HallKerkyacharianPicard1999}, which groups adjacent
coefficients into blocks $B_k$ and thresholds the entire block according to
its block energy $\sum_{i\in B_k}|d_i|^2$.  Levelwise hard thresholds and
Bayesian posterior-probability rules whose slab scale is proportional to
$\widehat\sigma$ fit directly into Proposition~\ref{prop:block}.  Block thresholding fits as
well.  The rotation table~\eqref{eq:gtable} computes band energies by testing
predicate membership $j\in F$, so replacing the single-coordinate
predicate $i=j$ by block membership $j\in B(i)$ yields a block-energy
comparison $\sum_{j\in B(i)}|a_j|^2-\kappa_{\ell(i)}p_F$ at the same cost of one loader pair per block.

\section{Construction of the sign polynomial}
\label{app:poly}
Any polynomial that satisfies Definition~\ref{def:design} would serve; the
choice affects only the constant in the degree.  We use a Chebyshev
expansion, for four reasons.  First, QSVT applies the polynomial itself to
the block eigenvalues, so the error that matters is the uniform error on
$[-1,1]$; a truncated Chebyshev series is within a factor $O(\log d)$ of the
best uniform approximation of the same degree, and its coefficient tail sum
gives an explicit, computable bound on that error.  Second, for a function
analytic near $[-1,1]$, such as $\operatorname{erf}(kx)$, the Chebyshev
coefficients decay geometrically, which gives the degree
$O(k\log\delta^{-1})=O(\gamma^{-1}\log\delta^{-1})$ \citep{GSLW2019}.
Third, parity is explicit, since an odd function has only odd Chebyshev terms, as
QSVT with a Hermitian block requires.  Fourth, standard phase-factor solvers
take Chebyshev coefficients as input and remain numerically stable at large
degrees \citep{Dong2021}, so the same coefficients serve the classical
compilation of the masks and the synthesis of the phase sequence.  The global
and levelwise rules use the same construction and differ only through
$\gamma$.

We take $P_d$ to be the truncated odd Chebyshev expansion of
$\operatorname{erf}(kx)$ with $k=\operatorname{erfc}^{-1}(\delta/3)/\gamma$,
so that $|\operatorname{erf}(kx)-\sgn x|\le\delta/3$ for $|x|\ge\gamma$.
Coefficients are computed by a discrete cosine transform on at least
$8(16k+64)$ Chebyshev nodes.  The degree $d$ is the smallest odd integer whose
coefficient tail sum is below $\delta/3$.  We then divide by $1+\delta/3$,
which guarantees $|P_d|\le1$ on $[-1,1]$.  With $\delta=10^{-3}$, the
observed maximum of $|P_d-1|$ on $[\gamma,1]$ is $5.8$--$6.0\times10^{-4}$.
The degree obeys $d\approx11.4/\gamma$ for
$\gamma\in[2\times10^{-4},5\times10^{-2}]$.  Minimax constructions can
reduce the constant.  Polynomials are evaluated by the Chebyshev three-term
recurrence.

\section{A coherent MAD extension}
\label{app:coherent-mad}

The threshold circuit analyzed in the main text estimates the noise scale
from the energy in the finest detail band.  In normalized coordinates this
estimate is $\widehat\sigma_{\mathrm{E}}^2/\|y\|_2^2=p_F/M$, where
$p_F=\sum_{i\in F}|a_i|^2$, $a_i=d_i/\|y\|_2$, and $M=|F|$.  The
threshold block uses $p_F$ directly, which is why the circuit can form its
cutoff with one load and one inverse load per block query.  For centered
Gaussian coefficients in a noise-only finest band, the energy estimate is
the maximum-likelihood estimate of $\sigma^2$.  Its role in the circuit
comes from the quadratic energy identity.  A median-based estimate would
require an additional coherent subroutine.  The construction below specifies a possible extension.  Quantitative
error-propagation bounds,
uncomputation-leakage guarantees, and loader-query budgets remain open.
The circuit and resource estimates in the main text use the energy estimate,
and the reported MAD benchmarks compute the scale classically.

\subsection{Normalized MAD as a rank statistic}

For wavelet denoising with centered Gaussian noise, the finest-band scale
estimate of \citet{DJ1994} is
$\widehat\sigma_{\rm MAD}=\operatorname{median}_{i\in F}|d_i|/q_G$ with
$q_G=\Phi^{-1}(3/4)$.  Define $x_i=|a_i|$ and let $\mu_F$ be the median of
$\{x_i:i\in F\}$.  The normalized MAD scale is $s_F=\mu_F/q_G$.  The hard
decision at level $\ell(i)$ is then
$$
|d_i|>\widehat\sigma_{\rm MAD}t_{\ell(i)}
\quad\Longleftrightarrow\quad
|a_i|^2>t_{\ell(i)}^2 s_F^2 .
$$
The overall norm cancels from the comparison, and one shared MAD can be
used with either common or level-dependent $t_\ell$.  For even $M$, the
usual numerical median is the average of the two central ordered
magnitudes.  A coherent implementation seeking to match the benchmark
convention should find both central order statistics and average them
before squaring.  Finding their squared magnitudes, averaging those squares,
and then using the result would give a different cutoff.

\subsection{Coherent evaluation of a trial rank}

A rank estimator should sample indices uniformly in $F$.  Direct
measurement of the wavelet state would instead weight index $i$ by
$|a_i|^2$.  Let
$$
F_M(u)=\frac{1}{M}\sum_{i\in F}\mathbf{1}\{x_i\le u\}
$$
be the empirical distribution of the normalized magnitudes.  A trial-rank
query for a value $u$ proceeds in three coherent stages.  First, prepare the
index register in $\frac{1}{\sqrt M}\sum_{i\in F}|i\rangle$ and, controlled
by $i$, apply the wavelet-state loader to a fresh work register and XOR it
with the index so that the probability of zero on the work register is
$|a_i|^2$ in index sector $i$.  Second, apply coherent amplitude estimation
and reversible arithmetic to store an approximation to $x_i$ (for instance
via $\arcsin|a_i|$) in a value register without measuring the index or the
estimate, compare the magnitude register with the trial value $u$, and mark
the accepting branch.  Third, apply amplitude estimation with this mark as
the good event, storing the result in a rank register \citep{Brassard2002};
for exact inner comparisons, the probability of the mark is $F_M(u)$, and
both the inner and outer estimation procedures and their inverses use the
repeatable wavelet-state loader.

The trial-rank circuit includes the comparison workspace and estimation
registers in the good-event preparation.  For an inner estimator whose
magnitude error is at most $\eta_x$ with probability at least $1-\alpha$,
uniformly in $i$, the actual marking probability $p(u)$ satisfies
$$
F_M(u-\eta_x)-\alpha
\;\le\;p(u)\;\le\;
F_M(u+\eta_x)+\alpha .
$$
Indeed, a good estimate for $x_i\le u-\eta_x$ is always marked, and a good
estimate for $x_i>u+\eta_x$ is never marked.  The outer estimator adds its
own probability error to these bounds.  A reversible search on a
fixed-point threshold grid can use the bounds to bracket the central
order statistics, retaining its comparison history for uncomputation (the
step-by-step reversal of intermediate arithmetic registers back to $\ket{0}$
so that they do not remain entangled with the output).  A comparison whose
rank interval contains the target rank requires finer precision or a declared
stopping rule.  Repeated or nearly tied values require a tie convention and
appropriate margins.  A rank guarantee alone does not imply small error in
the median value when there is a large gap between the relevant ordered
magnitudes.

\subsection{Applying the mask with a computed MAD scale}

After computing an estimate $\widehat s_F$ into a quantum register, the
threshold block must accept that register as a control.  One way to adapt
Proposition~\ref{prop:block} is to replace its rotation table by a
reversibly evaluated function.  For detail index $i$, loader index $k$, and
a represented scale value $s$, set
$$
g(i,k;s)=
\frac{\mathbf{1}\{i=k\}-t_{\ell(i)}^2s^2-\eta}{L_{\rm MAD}},
$$
where $\eta$ is the chosen comparison shift and $L_{\rm MAD}$ is fixed to
bound the table in absolute value by one over the supported register
range.  The controlled load--rotate--unload block then has selected
diagonal entry
$$
\beta_i(s)=
\sum_k|a_k|^2g(i,k;s)
=\frac{|a_i|^2-t_{\ell(i)}^2s^2-\eta}{L_{\rm MAD}} .
$$
It uses a scale-controlled rotation, whereas the energy construction
uses rotations fixed by coefficient equality and band membership.
The QSVT sign approximation and the protected scaling coefficients can
otherwise be treated as in the main construction.  The inverse scale
computation is applied after the controlled mask.  In the ideal
deterministic-scale limit this returns the scale workspace to zero.
With approximate coherent estimates one must account for any residual
correlation of the estimator workspace with the signal and include the
appropriate work state in the success test.

For a scale error $|\widehat s_F-s_F|\le\eta_s$, the change in squared
normalized cutoff at level $\ell$ is at most
$$
t_\ell^2\,\eta_s(2s_F+\eta_s).
$$
The corresponding perturbation of the signed gap, divided by
$L_{\rm MAD}$, should be budgeted together with the polynomial transition
width.  This matters most for coefficients near the cutoff, for which a
small scale error can change the hard decision.  An end-to-end MAD circuit would need a rank and value precision analysis, a bound on
workspace leakage after uncomputation, and a loader-query budget for
scale estimation and the mask.  These costs are separate from the
one-loader-pair threshold block of the energy-based construction.

\section{Reproducibility}
\label{app:repro}

The code, notebooks, and benchmark scripts that reproduce the numerical
results and figures in this paper are publicly available at
\url{https://github.com/BraniV/QThresh}.  The quantum circuit evaluations
and shot-based sampling routines use Qiskit~2.6.3 and run on the Qiskit Aer simulator.  The repository has four
parts.  The notebook
{\tt QThresh10\_loader\_only.ipynb} reproduces the degree-five loader-only
check discussed in Section~\ref{sec:toy}.  The standalone script {\tt
qthresh10\_experiments.py} generates all the numerical results in Tables~\ref{tab:resources},
\ref{tab:toy-current}, \ref{tab:dj-current}, and~\ref{tab:n512}.  The notebooks {\tt QThresh10\_toy.ipynb} and
{\tt QThresh10\_DJ\_levelwise.ipynb} call the shared benchmark routines to produce Figures~\ref{fig:toy} and~\ref{fig:signals}, respectively.
The script {\tt repeated\_noise.py} produces Table~\ref{tab:repeated} and the results
with rescaled cutoffs in Section~\ref{sec:repeated}, and {\tt fixed\_design.py} evaluates the
fixed-design masks quoted in Section~\ref{sec:dj}.  These two scripts need neither Qiskit nor Aer.

In all benchmarks, the thresholding constant is fixed at $c = 1.6$ and
$\log$ denotes the natural logarithm.  The software environment, the shot counts, and the random seeds for classical
noise generation and Aer circuit sampling are listed in the repository's
README.md.


\end{document}